\newif\ifanonymous
\anonymousfalse
\documentclass[conference,compsoc]{IEEEtran}
\IEEEoverridecommandlockouts

\usepackage{amssymb,amsmath}
\usepackage{graphicx} 
\usepackage{amssymb,amsmath}
\usepackage[most]{tcolorbox}
\usepackage[english]{babel}
\usepackage{graphicx} 
\usepackage{amsfonts}
\usepackage{amsthm}
\usepackage{tikz}
\usepackage{pgfplots}
\usepackage{hyperref}
\usepackage{cleveref}
\usepackage{bbold}
\usepackage[OT1]{fontenc}

\crefname{appendix}{Appendix}{Appendices}
\Crefname{appendix}{Appendix}{Appendices}

\usepgfplotslibrary{groupplots}

\usetikzlibrary{arrows.meta,positioning,calc}
\hypersetup{
    colorlinks=true,
    linkcolor=blue,
    filecolor=magenta,      
    urlcolor=blue,
    citecolor=blue,
    pdftitle={Bribers Paradise: Bribing Digital Identities With Digital Currencies} 
}
\usepackage{amsfonts}
\usepackage{amssymb}
\usepackage{mathtools}
\usepackage{enumitem}
\usepackage{dashbox} 
\usepackage{tikz}
\usetikzlibrary{arrows.meta, positioning,calc,math}
\usepackage{graphicx} %
\usepackage{siunitx}
\usepackage[nocompress]{cite}
\usepackage{pifont}

\newcommand{\cmark}{\ding{51}}%
\newcommand{\xmark}{\ding{55}}%

\newcommand{\aux}[0]{\ensuremath{\mathsf{aux}}}

\newcommand{\briberyrelation}{\mathcal{R}_{\mathsf{br}}}
\newcommand{\briberywitness}{w_{\mathsf{br}}}
\newcommand{\briberyinstance}{x_{\mathsf{br}}}

\newcommand{\Augment}{\mathsf{Augment}}

\newcommand{\evidencerelation}{\mathcal{R}_{\mathsf{ev}}}
\newcommand{\evidencewitness}{w_{\mathsf{ev}}}
\newcommand{\evidenceinstance}{x_{\mathsf{ev}}}
\newcommand{\evidenceaux}{\aux_{\mathsf{ev}}}
\newcommand{\actaux}{\aux_{\mathsf{act}}}

\usepackage{wasysym}
\usepackage{mdframed}
\usepackage{booktabs}
\usepackage{multirow}
\usepackage{xcolor}
\usetikzlibrary{positioning,quotes}
\usepackage{diagbox}
\usepackage{adjustbox}
\usepackage{xspace}
\usepackage{breqn}
\usepackage{rotating}
\usepackage{hyphenat}
\usepackage{xurl}
\usepackage{graphicx} 
\usepackage{soul}
\usepackage{enumitem}
\usepackage{tcolorbox}

\usepackage{standalone}
\usepackage{pgfplots}
\usepgfplotslibrary{groupplots}
\pgfplotsset{compat=1.18}

\usepackage{pdflscape}   
\usepackage{booktabs}    
\usepackage{array}       

\usepackage{pifont}

\crefname{appendix}{Appendix}{Appendices}
\Crefname{appendix}{Appendix}{Appendices}
\usepackage{framed}
\usepackage{amsmath}
\newcommand\istvan[1]{\textcolor{red}{\textbf{Istvan:} #1}}

\newcommand\nst[1]{\textcolor{blue}{\textbf{NST:} #1}}
\newcommand\stephen[1]{\textcolor{purple}{\textbf{Stephen:} #1}}

\newcommand{\eg}{\textit{e.g.,} }
\newcommand{\ie}{\textit{i.e.,} }
\newcommand{\etc}{\textit{etc.}}

\newcommand{\ppt}{\mathsf{PPT}}
\newcommand{\view}{\mathsf{View}}
\newcommand{\smartcontract}{\mathcal{SC}}

\newcommand{\tee}{\ensuremath{\mathsf{TEE}}}

\usepackage[multiple]{footmisc}

\definecolor{bribercol}{RGB}{151,51,49}    
\definecolor{bribeecol}{RGB}{33,111,78}    
\definecolor{witnesscol}{RGB}{110,75,147}  
\definecolor{worldcol}{RGB}{53,94,150}     
\definecolor{darkink}{RGB}{31,41,53}       

\usepackage[colorinlistoftodos,prependcaption]{todonotes} 
\newcommand{\aljosha}[1]{\todo[linecolor=blue,backgroundcolor=blue!25,bordercolor=blue,inline]{\textbf{Aljosha:} #1}\noindent}

\DeclareRobustCommand\encircle[1]{%
  \tikz[baseline=(X.base)] 
    \node (X) [draw, shape=circle, inner sep=0, fill=black, text=white] {\strut #1};%
}

\usepackage{amsthm}
\theoremstyle{definition}
\newtheorem{definition}{Definition}
\newtheorem{remark}{Remark}
\newtheorem{example}{Example}

\crefname{definition}{definition}{definitions}
\Crefname{definition}{Definition}{Definitions}
\newtheorem{theorem}{Theorem}
\crefname{theorem}{theorem}{theorems}
\Crefname{theorem}{Theorem}{Theorems}

\crefname{corollary}{corollary}{corollaries}
\Crefname{corollary}{Corollary}{Corollaries}

\newcommand{\protocol}{\ensuremath{\mathsf{DBP}}} 
\newcommand{\briber}{\ensuremath{\mathsf{briber}}}
\newcommand{\bribee}{\ensuremath{\mathsf{bribee}}}
\newcommand{\Witprov}{Witness-Provider\xspace}
\newcommand{\Ttp}{TTP\xspace}
\newcommand{\ttp}{\mathsf{TTP}}

\newcommand{\payoutadrset}{\ensuremath{\mathcal{P}}} 
\newcommand{\payoutadr}{\ensuremath{\mathsf{po}}} 
\newcommand{\state}{\ensuremath{\mathsf{st}}} 

\newcommand{\Prove}{\ensuremath{\mathsf{Prove}}}

\newcommand{\nf}{\ensuremath{\mathsf{nf}}} 

\newcommand{\udvs}{\ensuremath{\mathsf{UDVS}}\xspace}
\newcommand{\skeygen}{\ensuremath{\mathsf{SKeyGen}}}
\newcommand{\vkeygen}{\ensuremath{\mathsf{VKeyGen}}}
\newcommand{\psignn}{\ensuremath{\mathsf{PSign}}}
\newcommand{\pverifyy}{\ensuremath{\mathsf{PVerify}}}
\newcommand{\dsign}{\ensuremath{\mathsf{DSign}}}
\newcommand{\dverify}{\ensuremath{\mathsf{DVerify}}}
\newcommand{\Sim}{\ensuremath{\mathsf{Sim}}}
\newcommand{\tdset}{\ensuremath{\mathcal{T}}}
\newcommand{\td}{\ensuremath{\mathsf{td}}}
\newcommand{\junk}{\ensuremath{\mathcal{D}_{\mathsf{pub}}}}

\newcommand{\claimant}{\ensuremath{C}}

\crefname{proposition}{proposition}{propositions}
\Crefname{proposition}{Proposition}{Propositions}

\newcommand{\Setup}{\ensuremath{\mathsf{Setup}}}

\def\secpar{\ensuremath{\lambda}}

\def\sample{\ensuremath{\stackrel{R}{\leftarrow}}}
\def\adv{\ensuremath{\mathcal{A}}}
\newcommand{\negl}[1][]{%
\ensuremath{\mathsf{negl}(\ifthenelse{\equal{#1}{}}{\cdot}{\secpar})}%
}

\newcommand{\pp}{\ensuremath{\mathsf{pp}}}
\newcommand{\pk}{\mathsf{pk}}
\newcommand{\sk}{\mathsf{sk}}

\newcommand{\Eval}{\mathsf{Eval}}

\newcommand{\keygen}[0]{\ensuremath{\textsc{KeyGen}}}

\newcommand{\verify}[0]{\ensuremath{\textsc{Verify}}}

\newcommand{\crs}{\mathsf{crs}}

\newcommand{\setup}{\mathsf{Setup}}
\newcommand{\prove}{\mathsf{Prove}}
\newcommand{\act}{\mathsf{Act}}
\newcommand{\genwitness}{\mathsf{GenWit}}
\newcommand{\payout}{\mathsf{PayOut}}

\newcommand{\verifyy}{\mathsf{Verify}}

\usepackage{lipsum}

\usepackage{stfloats}
\usepackage{float}
\usepackage{import}
\usepackage{tablefootnote}
\usepackage{amsfonts}
\usepackage{amssymb}
\PassOptionsToPackage{hyphens}{url}
\usepackage{mathtools}
\usepackage{listings}
\lstdefinelanguage{json}{
  basicstyle=\ttfamily\footnotesize,
  stringstyle=\ttfamily,
  showstringspaces=false,
  breaklines=true,
  morestring=[b]"
}
\usepackage{mdframed}
\usepackage{multirow}
\usepackage{import}
\usepackage{algorithm}
\usepackage{algpseudocode}
\usepackage{varwidth}
\usepackage{enumitem}
\usepackage{tabularx}
\usepackage{array}
\usepackage{thmtools}
\usepackage{amsfonts}
\usepackage{hhline}
\usepackage{makecell}
\usepackage{xspace}
\usepackage{footnote}
\usepackage{tikz}
\usetikzlibrary{matrix,shapes,arrows,positioning,chains,calc}
\usepackage{adjustbox}
\usepackage{framed}
\usepackage{enumitem}
\usepackage{ulem}

\providecommand{\mkvred}[1]{\textcolor{red}{#1}}

\newcommand{\relation}{\mathcal{R}}

\newcommand*{\witness}{\ensuremath{\mathsf{w}}}

\newcommand{\deadline}{\ensuremath{\tau_a}}
\newcommand{\timeline}{\ensuremath{\tau}}

\newcommand{\pktee}{\ensuremath{\mathsf{pk}_T}}
\newcommand{\sktee}{\ensuremath{\mathsf{sk}_T}}
\newcommand{\proofwindow}{\ensuremath{\timeline_p'}}
\newcommand{\proofstart}{\ensuremath{\timeline_p}}
\newcommand{\teeurl}{https://24d1bc1ccbdbc7fb2e391d65e80e58e5e0e09c53-8080.dstack-pha1-prod9.phala.network/}
\newcommand{\teelink}[1]{\href{\teeurl}{#1}}
\newcommand{\reviewercontracturl}{https://etherscan.io/address/0xD58db8d9af1B905db4bBa3e77CEE275a726A5df1}
\newcommand{\reviewercontractlink}[1]{\href{\reviewercontracturl}{#1}}

\newcommand{\nfturl}{https://opensea.io/collection/0xf168670e314b148e14fde84793f43a80f264c1b8}
\newcommand{\nftlink}[1]{\href{\nfturl}{#1}}
\newcommand{\reviewurl}{https://cycle2.sp2027.ieee-security.org/review/}

\newcommand{\trustcenterurl}{https://trust.phala.com/app/24d1bc1ccbdbc7fb2e391d65e80e58e5e0e09c53}

\usepackage{pifont}

\numberwithin{equation}{section}

\newcommand{\amt}{\mathsf{amt}}

\newtcolorbox{takeaway}{
    colback=black!7,
    colframe=black!7,
    boxrule=0pt,
    arc=0pt,
    left=7pt,
    right=7pt,
    top=6pt,
    bottom=6pt,
    before skip=8pt,
    after skip=8pt
}

\newtcolorbox{bribery}{
    colback=red!7,
    colframe=red!7,
    boxrule=0pt,
    arc=0pt,
    left=7pt,
    right=7pt,
    top=6pt,
    bottom=6pt,
    before skip=8pt,
    after skip=8pt
}

\newcommand{\cf}[0]{\emph{cf.}\xspace}
\usepackage{algpseudocode}

\newtcolorbox{algobox}[1][]{
  enhanced,
  colback=white,
  colframe=black,
  boxrule=0.4pt,
  sharp corners,
  boxsep=0pt,
  left=6pt, right=6pt, top=6pt, bottom=6pt,
  width=\linewidth,
  lefthand ratio=0.5,
  lower separated=false,
  fontupper=\small,
  fontlower=\small,
  before skip=0.6\baselineskip,
  after skip=0.6\baselineskip,
  #1
}

\newtcolorbox{algobox*}[1][]{
  enhanced,
  colback=white,
  colframe=black,
  boxrule=0.4pt,
  sharp corners,
  boxsep=0pt,
  left=6pt, right=6pt, top=6pt, bottom=6pt,
  width=\linewidth,
  sidebyside,
  sidebyside align=top seam,
  sidebyside gap=1.5em,
  lefthand ratio=0.5,
  lower separated=false,
  fontupper=\small,
  fontlower=\small,
  before skip=0.6\baselineskip,
  after skip=0.6\baselineskip,
  #1
}

\newenvironment{algoproc}[2]{%
  \par\noindent\textsf{#1}\par\nobreak
  \noindent#2\par\nobreak
  \begin{algorithmic}[1]
}{%
  \end{algorithmic}\par
}

\newcommand{\procsep}{\par\addvspace{0.7\baselineskip}}
\algrenewcommand\alglinenumber[1]{\normalfont #1.}

\sethlcolor{gray!20}

\title{\emph{Briber's Paradise}:\\ Bribing Digital Identities With Digital Currencies}
\ifanonymous
\else
\author{
    \IEEEauthorblockN{Bence Soóki-Tóth}
    \IEEEauthorblockA{
        Aarhus University\\
    }
    \and
    \IEEEauthorblockN{Ábel Nagy\IEEEauthorrefmark{1}}
    \IEEEauthorblockA{
        Bocconi University, AI4I\IEEEauthorrefmark{2}        
    }
    \and
    \IEEEauthorblockN{Aljosha Judmayer}
    \IEEEauthorblockA{
        University of Vienna\\
    }
    \and
    \IEEEauthorblockN{István András Seres\IEEEauthorrefmark{1}}
    \IEEEauthorblockA{
        Princeton University\\
    }
    \and[\hfill\mbox{}\par\mbox{}\hfill]
    \IEEEauthorblockN{Nicholas Stifter}
    \IEEEauthorblockA{
        SBA Research\\
    }
    \and
    \IEEEauthorblockN{Stephen Newman}
    \IEEEauthorblockA{
        Princeton University\\
    }
    \and
    \IEEEauthorblockN{Gergely Biczók}
    \IEEEauthorblockA{
        Budapest University of Technology and Economics\\
    }
    \thanks{\IEEEauthorrefmark{1} Part of this work was done while at Eötvös Loránd University.}
    \thanks{\IEEEauthorrefmark{2} The Italian Institute of Artificial Intelligence}
}

\fi

\date{\today}

\begin{document}

\maketitle

\begin{abstract}

Digital identity systems are being deployed at national and supranational scale, with the European Union's Digital Identity Wallet (EUDIW) being the most prominent example. Together with the growing use of cryptographic attestations in digital services, these deployments make verifiable evidence of personal attributes and actions available to large parts of the population. We investigate how such evidence can be exploited to facilitate \emph{digital bribing attacks},
in which a briber offers digital rewards contingent on a bribee performing, or refraining from, a specified verifiable action.

Although digitally enforced bribery has previously been studied in specific settings, including e-voting and cryptocurrency-based systems, we demonstrate that the underlying mechanisms extend to a broader range of digital services and particularly identity infrastructures, posing a systemic security risk beyond individual applications. 
Bribers can combine cryptographically verifiable evidence with programmable payment mechanisms, e.g., smart contracts or trusted execution environments, to automate the verification of claims and enforcement of payments without requiring trust between the involved parties.

This work systematically investigates the feasibility of digital bribing, considering both how it can be carried out in practice and which countermeasures can be applied against it.
We first develop a generalized formal model of digital bribing. We then demonstrate its applicability through four concrete scenarios spanning both existing services and the EUDIW ecosystem, each accompanied by a working proof-of-concept implementation. We discuss countermeasures to these attacks, focusing on cryptographic techniques and protocol/interface design changes. 
Finally, we discuss broader implications, including principles for designing digital systems that resist trustless bribery, as well as challenges for mitigating such attacks without undermining the privacy guarantees and functionality of these envisioned digital identity systems.

\end{abstract}

\IEEEpeerreviewmaketitle
\section{Introduction}\label{sec:intro}
\begin{quote}
    \textit{Been spendin' most their lives\\
Livin' in a gangsta's paradise}

\hfill Coolio: Gangsta's Paradise (1995)
\end{quote}

Bribery has a documented history of almost four thousand years.
The first recorded prohibitions of and penalties for bribery date back to the Code of Hammurabi~\cite{harper1904code} in Babylonia (ca. 1750 B.C.).
References to bribery continue
\ifanonymous
\else
through ancient Egypt (the Turin Indictment Papyrus~\cite{e2023turin}, ca. 1150 B.C.) and ancient Greece (the bribery of the Delphi oracle recounted by Herodotus~\cite{rawlinson1909history})
\fi 
to the modern world, where bribery is estimated to cost the EU between €120 billion and €990 billion yearly~\cite{naurujoint, carrera2016cost}.

Bribery can be understood as an unauthorized side payment intended to influence an agent's conduct within an existing institutional or rule-governed relationship~\cite{rose1975economics,tirole1986hierarchies,groenendijk1997principal}.
In a \emph{digital bribing attack}, a briber uses a third-party source of trust, such as a trusted execution environment (TEE) or smart contract~\cite{wood2014ethereum,sabt2015trusted}, to condition a trustless reward payment on verifiable digital evidence of a specified action or outcome.
Consider, for example, a party that receives an issuer-signed credential containing a user's residential address.
A briber could offer a reward for disclosing the address of a designated individual.
If the credential permits independent verification, a smart contract or TEE can verify the disclosure and guarantee the release of a deposited reward.
Independent verification therefore allows for trustless, remote bribery~\cite{gyges16juels,puddu2019teevil}.
Compared to standard bribery, \emph{digital bribery} (DB) 
has the following particularly hazardous properties:
\begin{description}
    \item[Accessibility and scalability] Once a source of digital evidence and a payment condition have been identified, verification and settlement can be automated and reused remotely. 
    Widely deployed identity infrastructures further expand the potential reach.

    \item[Credible payment enforcement] A funded payment mechanism can reduce the risk of nonpayment and reject ineligible claims, reducing the reliance on reputation systems or prior relationships between the briber and the bribee.

    \item[Privacy and anonymity] Private payments, confidential execution, and zero-knowledge proofs can conceal payment information and private inputs~\cite{sasson2014zerocash,kosba2016hawk}. Where the action and evidence do not reveal the participant, these mechanisms and unlinkable credentials can also make participation harder to attribute~\cite{CamenischLysyanskaya2001,puddu2019teevil}.
\end{description}

The proliferation of digital identity systems reduces friction and creates new opportunities for automating digital bribery.
The European Union's Digital Identity Wallet (EUDIW) framework, for example, requires member states to make digital wallets available to citizens and residents for presenting certified attributes and creating qualified electronic signatures~\cite{EUDIARF2026}.
In the United States, multiple states have likewise deployed mobile driver's licenses (mDLs), allowing holders to present cryptographically verifiable identity attributes from digital wallets~\cite{cryptoeprint:2024/2010,lei2026mdl}.
Despite their legitimate purposes, these deployments extend identity-backed cryptographic functionality and institutional trust anchors to a broad population, providing potential bribers and bribees with an established trust infrastructure and creating opportunities for digital bribing at scale.
We argue that the resulting combination of digital currencies and digital identity infrastructures makes digital bribing a systemic security risk.

Prior work explores challenges related to (voter) coercion, trust-minimized execution environments and bribing in electronic voting, criminal smart contracts, identity leasing, and cryptocurrency systems~\cite{benaloh1994receipt,daian2018darkdaos,gyges16juels,puddu2019teevil,mccorry2018smart,austgen2023dao,kelkar2024complete}.
These analyses already highlight the hypothetical risk, but they remain domain-specific and do not consider the range of digital bribing attacks that governmental digital identity systems could facilitate at scale.
Beyond digital identity, evidence for DB can be derived from many unexpected sources by using cryptography and TEEs. This includes data from any standard TLS session, which can be made verifiable to third parties even if the service itself does not issue signed receipts~\cite{tlsnotaryTLSNotaryVerify,zhang2020deco}.

We extend prior work on DB by developing a generalized formal abstraction of digital bribing attacks and using it to analyze bribing threats in digital identity and attestation infrastructures.
We ask when digital evidence can support enforceable bribes, how attack patterns can be instantiated and reused across heterogeneous services, and which countermeasures and system designs hinder DB while preserving desirable privacy characteristics.
To highlight both the vulnerability of current infrastructures and the broad reach of the issue, we present four new and diverse examples of potential real-world bribery attacks against different services, three of them in the domain of digital identity, each accompanied by an open-source proof-of-concept implementation.

\textit{Our main contributions} are as follows:

\begin{description}
    \item[Generalized formal model] We develop a formal model of digital bribing that captures evidence generation, claim verification, and payment enforcement. We define security and privacy requirements and provide a common framework for analyzing attacks across heterogeneous identity and attestation systems.

    \item[Four concrete case studies] We apply the model to four case studies spanning existing digital services and the emerging EUDIW ecosystem: personal-data bounties, purchasing support for a citizens' initiative, paying for the issuance of a drug prescription, and acceptance-contingent rewards for academic peer reviewers.
    Each scenario is accompanied by a proof-of-concept (PoC) implementation
    \ifanonymous
    \footnote{\url{https://anonymous.4open.science/r/bribers-paradise-7255/}.}
    \else
    \footnote{See:~\url{https://github.com/bencesookitoth/bribers-paradise}.}
    \fi
    demonstrating technical feasibility.

    \item[Countermeasures] Using our model, we identify which countermeasures are effective and which are not, all while preserving the privacy guarantees of the underlying system. Our results also highlight that generic protective measures against digital bribery are difficult to achieve.
\end{description}

We review the relevant background in~\Cref{sec:background}.
We present our bribery syntax and its security and privacy requirements in~\Cref{sec:sys_model}.
\Cref{sec:case_studies} presents our four case studies.
We discuss cryptographic countermeasures in~\Cref{sec:countermeasures} and takeaways and future work in~\Cref{sec:discussion}.
We review our related work in~\Cref{sec:related_work}. Finally, we conclude our paper in~\Cref{sec:conclusion}.

\section{Background}\label{sec:background}
We review three technological building blocks used in our digital bribery case studies: trusted execution environments, cryptocurrencies with programmable payments, and digital identity systems. 

\subsection{Trusted Execution Environments}\label{sec:tee_prelims}
A trusted execution environment (TEE) provides an isolated execution context intended to protect a program's code and data from other software on the host and even from the administrator, subject to the TEE's hardware and software trust assumptions. Some TEEs support \emph{remote attestation}: a verifier can check that a particular program is running in a specified protected environment. Where supported, sealed storage can also protect persistent secrets for that environment. These properties are not universal: mobile secure elements and platform-controlled TEEs may expose only restricted cryptographic interfaces, whereas other platforms allow developers to deploy application-specific code.

In a bribery protocol, an attested program can act as a party trusted by both participants, checking otherwise private evidence and authorizing a payment if a specified condition holds. Unlike a transparent smart contract, it can process secrets without publicly revealing them. This benefit requires additional trust assumptions, including the security of the hardware, the attestation mechanism, and the deployed code. Prior work has considered the abuse of TEEs in identity-leasing settings~\cite{puddu2019teevil}.

\subsection{Cryptocurrencies and Smart Contracts}\label{sec:crypto_prelims}
Smart contracts, anticipated in Szabo's early work~\cite{szabo1997formalizing} and popularized by Ethereum~\cite{ethereum}, are programs whose execution and state transitions are enforced by a blockchain's consensus rules. A contract can evaluate publicly specified predicates over submitted inputs and hold or transfer cryptocurrency. In particular, a briber can escrow a reward in advance and make its release conditional on submission of an input that satisfies a predicate, reducing the need for either party to trust the other to complete the exchange~\cite{bonneau2018hostile,judmayer2021sok,mccorry2018smart,sooki2025bribers}.

Public smart-contract execution is generally transparent: ordinary contract inputs and state are visible to blockchain observers, and running on-chain does not by itself give contracts confidential storage. Verification involving secret inputs therefore requires an additional privacy mechanism, such as a zero-knowledge proof~\cite{goldwasser2019knowledge} (ZKP) or an off-chain trusted component. A ZKP may establish that a predicate holds without revealing its witness; it does not, by itself, deliver the underlying data to the briber. We distinguish evidence verification from delivery of any information sought by the bounty.

\subsection{Digital Identity Systems}\label{sec:digital_identity_prelims}
A digital identity system enables an issuer to attest to a subject's attributes and a verifier (or \emph{relying party}) to validate claims about those attributes. In a credential-based architecture, the issuer signs a credential, a holder stores it, and the holder produces a \emph{presentation} for a relying party. Depending on the scheme, a presentation may disclose selected attributes, prove predicates about attributes, or demonstrate possession of a device-bound secret. Guarantees also differ substantially between schemes: issuer authenticity does not automatically imply holder authentication, presentation unlinkability, or protection against transfer of evidence to third parties.


\subsubsection{European Digital Identity Ecosystem}\label{sec:eudiw}
The European Digital Identity Framework, established by Regulation (EU) 2024/1183~\cite{EUDI2024}, provides a legal and technical basis for European Digital Identity Wallets (EUDIWs). The envisioned ecosystem involves issuers of person-identification data and other attestations, wallet holders, and relying parties that request attribute presentations. Supported credential formats and presentation protocols differ in their disclosure and device-binding properties; we therefore formulate our attacks against the concrete evidence available to a relying party, rather than assuming that every EUDI wallet presentation is transferable.

The standard has two core formats. The first is the selectively disclosable JSON Web Token (SD-JWT) family, in which a signed credential can commit to individual attribute disclosures. The second is the mdoc format of the ISO mobile driving license standard~\cite{ISO18013-5}, which is also used in the US~\cite{AAMVA-mDL}. Both achieve selective disclosure through issuer-signed salted hashes of attributes. A holder may reveal selected disclosures to a relying party, which can verify them against the issuer's signature. Whether the relying party can later reuse that evidence depends on the exact format, any key-binding requirements, and which presentation artifacts it retained. Our personal-data bounty case study,~\cf~\Cref{sec:bounty_contract}, examines the consequences when an adversarial relying party can assemble independently verifiable evidence of a targeted attribute or identity linkage.

\section{System and Model}\label{sec:sys_model}
We assume an environment in which a \emph{briber} incentivizes a \emph{bribee} to perform an action by an action deadline $\deadline$. We assume that the action, once performed, is irreversible.
Payments are made through a \emph{payment settlement layer} (\eg a cryptocurrency or other digital financial rails) on which transactions are irrevocably settled.\footnote{In traditional digital financial systems, transactions can be reversed, making the payout function reversible. Thus, criminals tend to cash out or forward incoming funds immediately to prevent such reversals. These countermeasures --- and the availability of cryptocurrencies, whose transactions are hard to reverse --- motivate our assumption that settled transactions cannot be reversed and that the privacy of the transacting parties is preserved.} We denote the set of possible payout addresses in the settlement layer by $\payoutadrset$.
Our formalization focuses on \emph{digital bribing} scenarios in a synchronous communication model. We consider a generic party $P$ with key pair $(\pk_P,\sk_P)\gets\keygen(1^\lambda)$, where $\sk_P$ comprises all secrets $P$ holds (\eg wallet or signature keys) and $P$ executes $\keygen(\cdot)$ with private randomness. We distinguish four types of entities.
\begin{description}
    \item[Briber(s)] Any entity that offers a monetary reward to influence other agents' actions or decisions.
    \item[Bribee(s)] Any entity to whom the briber offers a monetary reward in exchange for an action. This entity can receive payouts to a payout address $\payoutadr_{\bribee} \in \payoutadrset$.
    \item[\Witprov] An entity that can provide a digital witness that an action has been performed. Depending on the bribing scenario, this may be the bribee, a signer, an authenticated data-feed oracle~\cite{zhang2016towncrier}, a multi-party computation (MPC) participant~\cite{kelkar2025breaking}, a TLS notary~\cite{lauinger2025janus,zhang2020deco}, a proof-of-work provider~\cite{judmayer2021sok}, and so forth.
    \item[\Ttp] Fair exchange (and therefore digital bribery) is impossible without a trusted third party~\cite{pagnia1999impossibility}. Thus, we assume a programmable platform trusted by both the briber(s) and bribee(s). We instantiate this TTP with a \emph{quasi} Turing-complete~\cite{wood2014ethereum} (i.e., step-bounded) smart contract~\cite{szabo1996smart} or a TEE~\cite{sabt2015trusted}.
\end{description}

\subsection{Model}\label{sec:bribery_syntax}
We model digital bribery as a two-layer construction. First, a \Witprov produces instances of an \emph{evidence relation}, such as signed documents or TLS notary attestations. When provided by a third party rather than a bribee, these may serve another, legitimate purpose. Second, a briber publishes a \emph{bribery relation},~\ie a predicate over attested data, and a bribee claims the bribe by proving possession of an attestation satisfying this predicate,~\cf~\Cref{fig:relation-boxes}. For a summary of our notations see~\Cref{sec:notations}.

We are primarily interested in bribery attacks that produce digital evidence. First, we define a bribery language in which the bribee must prove membership. The natural class of such languages is NP, as membership must be verified in polynomial time.

\begin{definition}[NP relation~\cite{Cook1971}]\label{def:np_relation}
A relation $\mathcal{R}\subseteq\{0,1\}^*\times\{0,1\}^*$ is an \emph{NP relation} if there exists a polynomial $p$ such that (i) $|w|\le p(|x|)$ for all $(x,w)\in\mathcal{R}$, and (ii) $(x,w)\in\mathcal{R}$ is decidable by a deterministic polynomial-time algorithm, its \emph{decider}. We write $\mathcal{R}(x,w)=\mathbb{1}_{(x,w)\in\mathcal{R}}$, and $\mathcal{L}_{\mathcal{R}}:=\{x\mid\exists w:\mathcal{R}(x,w)=1\}$ for the induced language.
\end{definition}

\begin{definition}[Relation augmentation]\label{def:wrapping}
Let an evidence relation $\evidencerelation$ be an NP relation, $p(\cdot)$ a polynomial, and $\Eval$ a deterministic polynomial-time predicate. 
The \emph{augmentation} of $\evidencerelation$ by $\Eval$ is defined by
\begin{align*}
    \briberyrelation := \Augment[\evidencerelation,\Eval] = \\
    \Bigl\{\, \bigl((\evidenceinstance,\briberyinstance),(\evidencewitness,\briberywitness)\bigr) \;\Big|\;\evidencerelation (\evidenceinstance,\evidencewitness)=1\;\wedge \\
        \begin{aligned}[c] 
            &|\briberywitness|\le p(|\evidenceinstance|+|\briberyinstance|)\; \wedge\; \Eval(\evidenceinstance,\briberyinstance,\evidencewitness,\briberywitness)=1 
        \end{aligned} 
    \,\Bigr\}.
\end{align*}
We call $\evidencerelation$ the \emph{evidence} relation and the output of $\Augment[\evidencerelation,\Eval]$ the \emph{bribery} relation ($\briberyrelation$), with $\briberyinstance$ and $\briberywitness$ as additional public and private data, respectively.
\end{definition}

Augmentation imposes no requirements on $\evidencerelation$ beyond being an NP relation. In particular, constructing a bribery relation $\briberyrelation$ from an evidence relation $\evidencerelation$ cannot be prevented. One can only prevent the bribery relation from being \emph{meaningful},~\cf~\Cref{sec:countermeasures}.

A non-interactive argument $(\Setup,\Prove,\verifyy)$ for an NP relation $\mathcal{R}$ consists of probabilistic polynomial-time (PPT) algorithms $\crs\gets\Setup(1^\lambda,\mathcal{R})$, $\pi\gets\Prove(\crs,x,w)$, and $b\gets\verify(\crs,x,\pi)$~\cite{feige1990multiple}. We require \emph{correctness}, \ie $\verifyy$ accepts honestly generated proofs for $(x,w)\in\mathcal{R}$ (see \ref{sec:claim_correctness}), and \emph{soundness}, \ie if a prover convinces a verifier (with high probability), then the prover must know a witness from the \Witprov for the statement (see \ref{sec:claim_soundness}).

\subsubsection{Evidence Relations}
\begin{example}[Signature Relation]
The most natural evidence relation is the signature relation $\mathcal{R}_{\mathsf{Sign}}$, where the instance is $\evidenceinstance = (\pk_{\bribee}, m) $ for some message $m$ (a credential, a ballot, an e-prescription, etc.), and the evidence is a valid signature on the message ($\evidencewitness = \sigma$) satisfying:
\begin{equation}\label{eq:bribery_signature_relation}
    \mathcal{R}_{\mathsf{Sign}}:=\{((\pk_{\bribee},m),\sigma)\vert \verifyy(\pk_{\bribee},m,\sigma)=1\}\enspace.
\end{equation}
This corresponds to digital bribing scenarios in which the briber wants to obtain a valid signature $\sigma$ on a particular message $m$ from the bribee, such as a drug e-prescription~\cf~\Cref{sec:bribing_medical_doctors}. 
In this case, the \Witprov is the bribee and the witness is the signature $\sigma$ on the message.\footnote{The term \emph{witness} is overloaded here: we use it to refer to the signature itself as a witness for the NP relation, but in the context of cryptographic signatures, it refers to the private key needed to generate a signature.}
The relation $\mathcal{R}_{\mathsf{Sign}}$ for bribery has been extensively studied and implemented in the literature~\cite{liquefaction,austgen2023dao,kelkar2024complete,sooki2025bribers}. 

In this example, the evidence relation is $\evidencerelation := \mathcal{R}_{\mathsf{Sign}}$.
The briber then defines a \emph{predicate} ($\Eval$) and additional data, and publishes the bribery offer, which induces a bribery relation $\briberyrelation$ by augmenting the signature relation with this predicate:


\begin{align*}
    \briberyrelation := 
    \Bigl\{\, \bigl((\briberyinstance,\pk_{\bribee},m,\sigma),\briberywitness\bigr) \;\Big|\; \\
      \verifyy(\pk_{\bribee},m,\sigma)=1\\
      \wedge\; \Eval\bigl(\pk_{\bribee},\briberyinstance,m,\sigma,\briberywitness\bigr)=1 \,\Bigr\}
\end{align*}
The public claim data $\briberyinstance$ can contain additional information such as a deadline $\deadline$ for the action, a payout address $\payoutadr\in\payoutadrset$, a nullifier $\nf$, or other context such as the time of the claim. The additional private data $\briberywitness$ can include selective disclosures of an SD-JWT~\cite{AAMVAmDL} or the opening of a committed TLS transcript~\cite{tlsnotaryTLSNotaryVerify}.
Typically, $\Eval$ can also check a property of the attested message $m$ (possibly using $\briberywitness$) and that $\nf$ does not include $H(m)$ (for a collision-resistant hash function $H$), so that the \Ttp~ pays at most once per message. 
Crucially, $\briberyrelation$ is also an NP relation and every accepting witness contains a valid signature attesting $\verifyy(\pk_{\bribee},m,\sigma)=1$.

\end{example}

\begin{figure}[t]
\centering
\begin{tikzpicture}[
 font=\footnotesize,
 rel/.style={font=\footnotesize,inner sep=1pt},
 implication/.style={double,double distance=.55pt,-{Stealth[length=2mm,width=1.5mm]},line width=.3pt},
 seclabel/.style={font=\tiny,fill=white,inner sep=.6pt,text=black}
]
\draw[fill=white,draw=black,line width=.65pt,rounded corners=1.5pt]
 (0,0) rectangle (7.95,4.15);
\node[anchor=north west,font=\bfseries\footnotesize]
 at (.18,4.02) {Bribery relations $\briberyrelation$};
\node[rel] (data) at (1.5,3.14) {$\mathcal R_{\mathsf{data}}$};
\node[rel] (vote) at (3.06,3.14) {$\mathcal R_{\mathsf{vote}}$};
\node[rel] (drug) at (4.84,3.14) {$\mathcal R_{\mathsf{drug}}$};
\node[rel] (conf) at (6.40,3.14) {$\mathcal R_{\mathsf{conf}}$};
\draw[fill=black!12,draw=black!65,line width=.6pt,rounded corners=1.5pt]
 (.35,.30) rectangle (7.60,1.88);
\node[anchor=south west,font=\bfseries\footnotesize]
 at (.56,.42) {Evidence relations $\evidencerelation$};
\node[rel, align=center] (issue) at (1.5,1.27) {$\mathcal{R}_{\mathsf{Issue}}$\\
   {\scriptsize(\cf~\Cref{eq:evidence_issue_relation})}};
\node[rel, align=center] (sign) at (3.74,1.27)
  {$\mathcal{R}_{\mathsf{Sign}}$\\
   {\scriptsize(\cf~\Cref{eq:bribery_signature_relation})}};
\node[rel, align=center] (tls) at (6.40,1.27) {$\mathcal{R}_{\mathsf{TLS}}$\\
   {\scriptsize(\cf~\Cref{eq:evidence_tls_relation})}};
\draw[implication] (data.south) -- node[seclabel,above=5pt,sloped,pos=.46] {\Cref{sec:bounty_contract}} (issue.north);
\draw[implication] (vote.south) -- node[seclabel,above=5pt,sloped,pos=.48] {\Cref{sec:bribing_austrian_voters}} ([xshift=-8pt]sign.north);
\draw[implication] (drug.south west) -- node[seclabel,above=5pt,sloped,pos=.48] {\Cref{sec:bribing_medical_doctors}} ([xshift=8pt]sign.north);
\draw[implication] (drug.south east) -- node[seclabel,above=5pt,sloped,pos=.51] {\Cref{sec:bribing_medical_doctors}} ([xshift=-9pt]tls.north);
\draw[implication] (conf.south) -- node[seclabel,above=5pt,sloped,pos=.52] {\Cref{sec:bribing_reviewers}} (tls.north);
\end{tikzpicture}
\caption{Bribery NP relations and their underlying evidence NP relations. Each implication means that a satisfying statement--witness pair for the bribery relation induces a satisfying statement--witness pair for the corresponding evidence relation,~\cf~\Cref{sec:case_studies}.}
\label{fig:relation-boxes}
\end{figure}
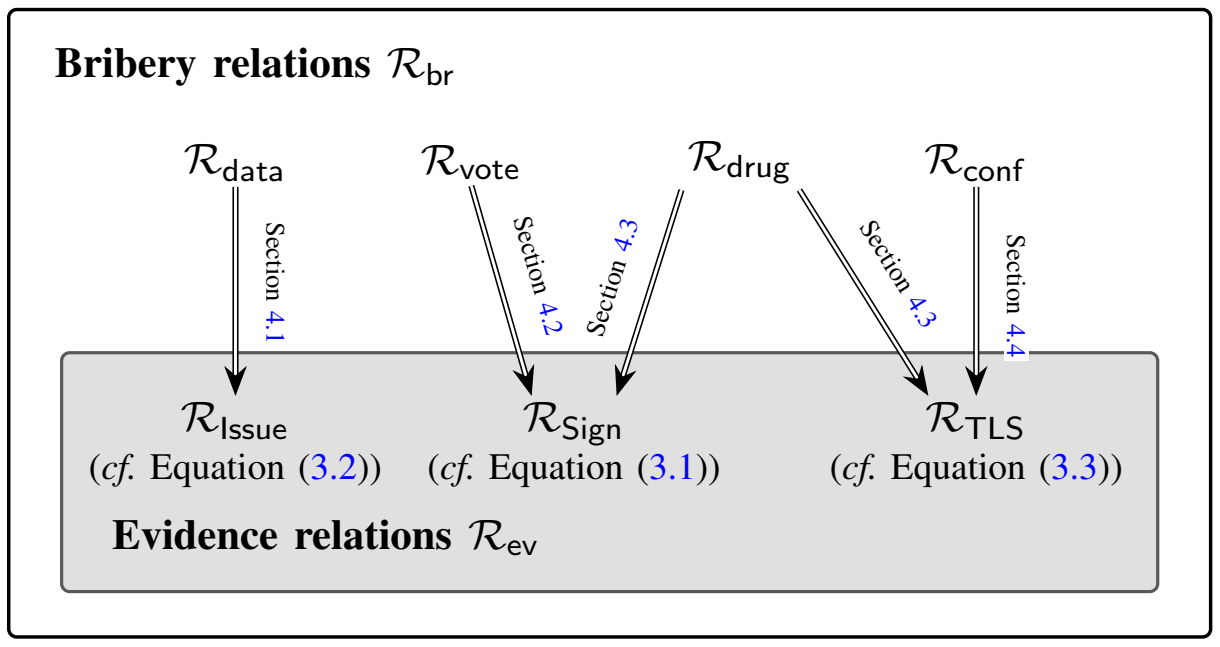
\Cref{fig:relation-boxes} illustrates how the bribery relations in our PoCs augment these evidence relations.

\begin{example}[Credential issuance relation]
An issuer-certified credential gives rise to an evidence relation
$\mathcal{R}_{\mathsf{Issue}}$. We review the syntax of anonymous credentials in~\Cref{sec:anonymous_credential_syntax}. Let $\pk_I$ be an issuer's public key, $\mathsf{schema}$ a credential schema, $\mathbf{a}$ the vector of certified attributes (\cf~\Cref{lst:pid-claims}), and $\mathsf{cred}$ a credential. With $\evidenceinstance=(\pk_I,\mathsf{schema})$ and
$\evidencewitness=(\mathbf{a},\mathsf{cred})$, define
\begin{equation}\label{eq:evidence_issue_relation}
\begin{aligned}
\mathcal{R}_{\mathsf{Issue}} := \bigl\{&((\pk_I,\mathsf{schema}),
 (\mathbf{a},\mathsf{cred}))\;\big|\\[-2pt]
 &\mathsf{AC.Show}(\pk_I,\mathsf{schema},
 \mathbf{a},\mathsf{cred})=1\bigr\}.
\end{aligned}
\end{equation}
Here, $\mathsf{AC.Show}$ checks credential authenticity and its
binding to the certified attributes ($\mathbf{a}$) under the specified schema. The issuer is the \Witprov, so issuance may precede the bribe. For the personal-data bounty contract, $\Eval$ also tests whether $\mathbf{a}$ contains the requested information,~\cf~\Cref{sec:bounty_contract}.
\end{example}

\begin{lstlisting}[language=json, caption={Illustration of an EUDI credential's attribute list. This is salted, subsequently hashed, and finally ECDSA-signed by the issuer.}, label={lst:pid-claims}]
{"verified_claims": {"verification": {"trust_framework": "eidas",
  "time": "2026-03-11 12:29:34", "evidence": [{"type": "electronic_record",
  "document_details": {"type": "EudiPid"}}]}, "claims": {"given_name": "Erika",
  "family_name": "Mustermann", "birthdate": "1964-08-12",
  "address": {"street_address": "HEIDESTRASSE 17"}}}}
\end{lstlisting}

\begin{example}[TLS attestation relation]
An attested TLS session between a server and a client yields the evidence relation
$\mathcal{R}_{\mathsf{TLS}}$. Let $\pk_N$ be the public key of a TLS
notary $N$, $\mathsf{srv}$ the authenticated server identity, $\mathsf{ctx}$
the verification context, $T$ the transcript, and $\pi_N$ the attestation.
For $\evidenceinstance=(\pk_N,\mathsf{srv},\mathsf{ctx})$ and
$\evidencewitness=(T,\pi_N)$, define
\begin{equation}\label{eq:evidence_tls_relation}
\begin{aligned}
\mathcal{R}_{\mathsf{TLS}} := \bigl\{&((\pk_N,\mathsf{srv},\mathsf{ctx}),
(T,\pi_N))\;\big|\\[-2pt]
&\mathsf{TLS.Verify}(\pk_N,\mathsf{srv},\mathsf{ctx},T,\pi_N)=1
\bigr\}.
\end{aligned}
\end{equation}
The verifier checks that $T$ is cryptographically bound to an
authenticated session with $\mathsf{srv}$, as certified by the notary $N$.
The predicate $\Eval$ may then inspect the attested content, as in
our e-prescription and peer-review bribery examples,~\cf~\Cref{sec:bribing_medical_doctors,sec:bribing_reviewers}.
\end{example}

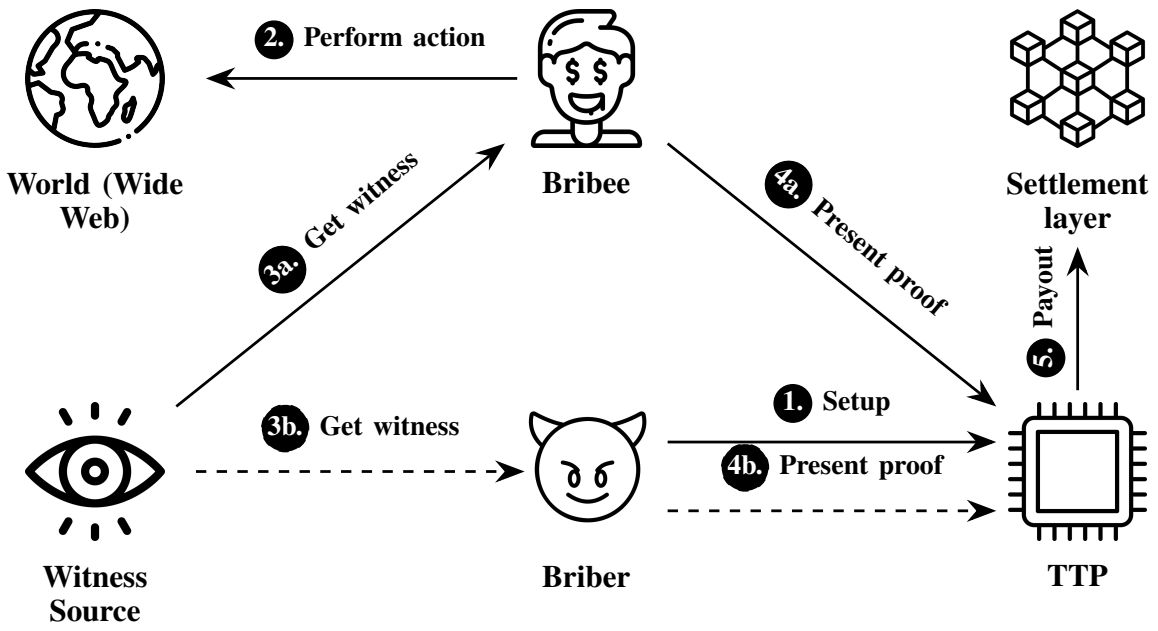
\begin{figure}
    \centering
    \scalebox{0.65}{%
    \begin{tikzpicture}[
  >={Stealth[length=3mm]},
  lbl/.style={font=\bfseries\small, align=center},
  arrlbl/.style={font=\bfseries\footnotesize, align=center},
]

\node at (0,4) (world) {\includegraphics[width=40pt]{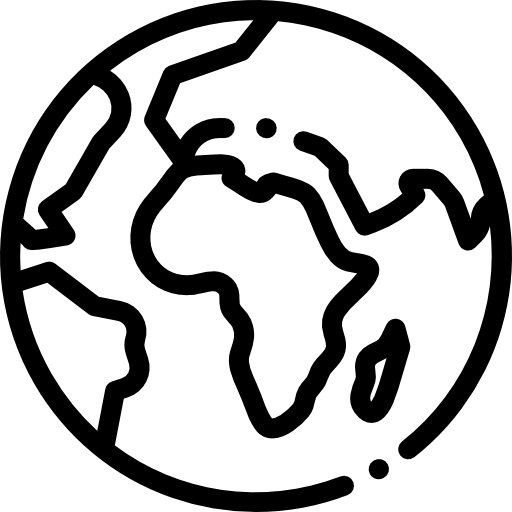}};
\node[lbl, below=of world, yshift=10mm] {World (Wide\\Web)};

\node at (0,0) (witness) {\includegraphics[width=40pt]{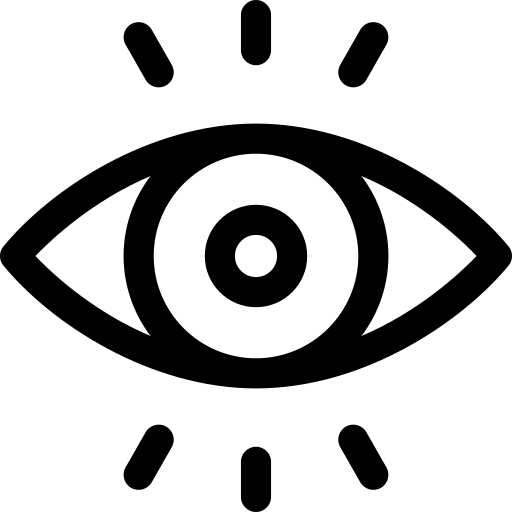}};
\node[lbl, below=of witness, yshift=10mm] {Witness\\Source};

\node at (5,0) (briber) {\includegraphics[width=40pt]{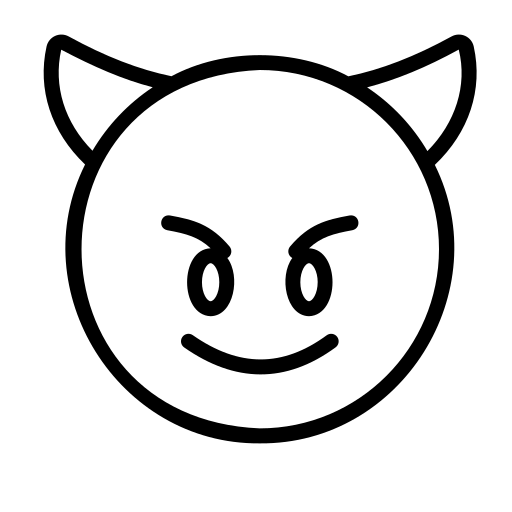}};
\node[lbl, below=of briber, yshift=10mm] (bribert) {Briber};

\node at (10,0) (tee) {\includegraphics[width=40pt]{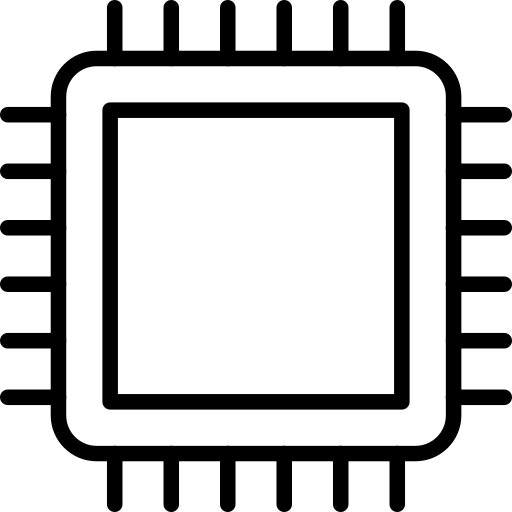}};
\node[lbl, below=of tee, yshift=10mm] {TTP};

\node at (5,4) (bribee) {\includegraphics[width=40pt]{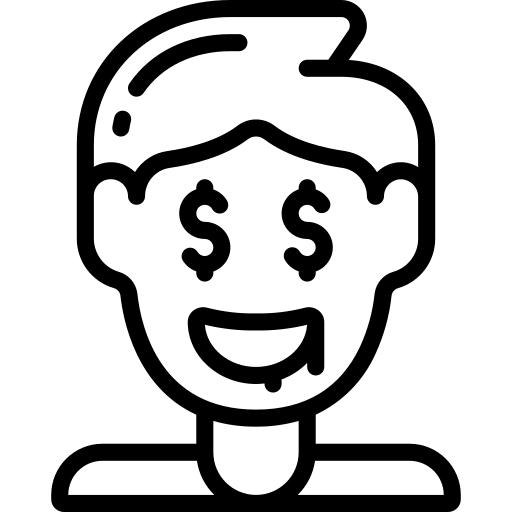}};
\node[lbl, below=of bribee, yshift=10mm] (bribeet) {Bribee};

\node at (10,4) (proof) {\includegraphics[width=40pt]{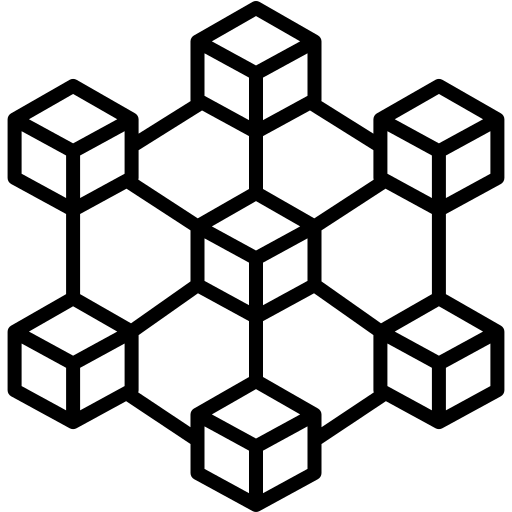}};
\node[lbl, below=of proof, yshift=10mm] (prooft) {Settlement\\layer};

\draw[->, thick, transform canvas={yshift=3mm}] (briber) -- (tee)
  node[midway, above=2pt, arrlbl] {\encircle{1.} Setup};
\draw[->, thick,dashed, transform canvas={yshift=-4mm}] (briber) -- (tee)
  node[midway, above=2pt, arrlbl] {\encircle{4b.} Present proof};


\draw[->, thick, transform canvas={xshift=3mm}, shorten <=5pt] (bribee) -- (world)
  node[midway, above=2pt, arrlbl, rotate=0, yshift=0] {\encircle{2.} Perform action};

\draw[->, thick, transform canvas={xshift=0mm}, shorten <=0pt] (witness) -- (bribee)
  node[midway, above=2pt, arrlbl, rotate=40, xshift=3mm] {\encircle{3a.} Get witness};

\draw[->, thick, dashed, transform canvas={xshift=2mm},] (witness) -- (briber)
    node[midway, above=2pt, arrlbl] {\encircle{3b.} Get witness};


\draw[->, thick, transform canvas={xshift=0mm}, shorten <=0pt] (tee) -- (prooft)
  node[midway, above=2pt, arrlbl, rotate=90, yshift=0mm] {\encircle{5.} Payout};

\draw[->, thick, transform canvas={xshift=-0mm}, ] (bribee) -- (tee)
  node[midway, above=2pt, arrlbl, rotate=-40, yshift=0mm] {\encircle{4a.} Present proof};
\end{tikzpicture}
}
\caption{The briber \encircle{1} sets up program code for the fair exchange of the requested action and reward. The bribee \encircle{2} performs the desired action in the world. Then either the briber or the bribee \encircle{3a}/\encircle{3b} obtains a witness of the completed action and can later \encircle{4a}/\encircle{4b} present it to the trusted third party (TTP). Finally, \encircle{5} the TTP settles the payments upon receiving a valid proof generated using the witness.}
    \label{fig:system_model}
\end{figure}

\subsubsection{Digital Bribery Protocol}
We now formalize the algorithms and parameters required for a digital bribery protocol for NP relations,~\cf~\Cref{fig:system_model}.
\begin{definition}\label{def:bribery}(Digital bribery protocol (\protocol)) A digital bribery protocol $\protocol=(\Setup, \act, \genwitness, \prove, \verifyy, \payout)$ for an efficiently decidable bribery offer relation $\briberyrelation$ with an evidence relation $\evidencerelation$, s.t. \[
\briberyrelation\bigl(
    (\evidenceinstance,\briberyinstance),
    (\evidencewitness,\briberywitness)
\bigr)=1
\implies
\evidencerelation(
    \evidenceinstance,\evidencewitness
)=1\enspace,
\] consists of the following six $\mathsf{PPT}$ algorithms.
   \begin{description}
    \item[\protocol.\Setup$(1^\lambda, \briberyrelation, d,\amt_{b}, \timeline) \rightarrow (\pp,\pk_{\ttp},\pi_{\ttp})$.] The briber executes this algorithm to set up the $\ttp$ (\ie a smart contract or TEE) with program code for the bribery relation $\briberyrelation$, bribe and deposit amounts $\amt_b$, $d$  (s.t. $d\geq \amt_b$), and timeline $\timeline$ (a set of timestamps specifying time bounds for each action, \eg $\timeline_a$ for performing the bribed action, and $[\proofstart, \proofwindow]$ for the interval for proving compliance). It returns the public parameters $\pp$, the public key of the $\ttp$, and a proof $\pi_{\ttp}$ of correct $\ttp$ setup. All subsequent algorithms (except $\genwitness$) take $\pp$ as implicit input.

    \item[$\protocol.\act(\briberyrelation,\briberyinstance,\pk_{\bribee})\rightarrow\{(\briberywitness,\actaux),\bot\}$.]  The bribee identified by $\pk_{\bribee}$ performs the action specified by $\briberyinstance$, yielding a bribery witness $\briberywitness$ and optional auxiliary information $\actaux$, or $\bot$. A successful claim must be bound to a payout address identifying the intended recipient. The binding may be established through $\briberyinstance$, $\briberywitness$ or an authenticated claim.
    This algorithm is executed by the bribee.

    \item[$\protocol.\genwitness (\evidencerelation, \evidenceinstance,\evidenceaux,\actaux) \rightarrow \{ \evidencewitness, \bot \}$.] Given an evidence relation $\evidencerelation$, the algorithm outputs a witness $\evidencewitness$ satisfying $\evidencerelation(\evidenceinstance,\evidencewitness)=1$, or $\bot$ otherwise.
    This algorithm is executed by the \Witprov, which may be the bribee, the \Ttp, or an uninvolved third party, \eg a government body. Its execution may therefore precede the initial execution of $\protocol.\Setup$.
    
    \item[$\protocol.\prove (\briberyrelation, (\briberyinstance,\evidenceinstance),(\briberywitness,\evidencewitness),\actaux, \timeline) \rightarrow\{ \pi, \bot \}$.] Given the statement $(\briberyinstance,\evidenceinstance)$, witnesses $(\briberywitness,\evidencewitness)$, and optionally auxiliary information $\actaux$, this algorithm generates a proof $\pi$ for membership in $\mathcal{L}_{\briberyrelation}$ that can later be verified by the $\ttp$, and outputs $\bot$ if proof generation fails.
    
    \item[$\protocol.\verifyy (\briberyrelation,(\briberyinstance,\evidenceinstance),\pi,\tau) \rightarrow \{ 0,1\} \times (\payoutadrset \cup \{\bot\})$.] 
    This algorithm is executed by the $\ttp$ to determine whether $\pi$ establishes that the requested action corresponds to $(\briberyinstance,\evidenceinstance)$ according to timeline $\tau$. On successful verification, it outputs $(1,\payoutadr_{\bribee})$, where $\payoutadr_{\bribee}\in\payoutadrset$ identifies the payout address entitled to receive the bribe. Otherwise, it outputs $(0,\bot)$. The payout address is determined from the verified public statement or from an authenticated, proof-bound claim.
    This algorithm is always executed by the \Ttp.
    
    \item[$\protocol.\payout (\briberyrelation,\briberyinstance,\payoutadr_{\bribee},d,\amt_b) \rightarrow \{ 0,1 \}$.] On successful verification, the $\ttp$ executes this algorithm to transfer the bribe amount $\amt_b$ to $\payoutadr_{\bribee}$, triggering settlement of the deposit $d$. It outputs a bit indicating whether the settlement was successful. The \Ttp rejects claims that have already been settled and enforces the escrow balance. This algorithm is executed by the \Ttp.
\end{description} 
\end{definition}


$\protocol.\genwitness$ and $\protocol.\prove$ can be multi-party protocols, \eg TLSNotary,~\cf~\Cref{sec:bribing_medical_doctors}.


\subsubsection{Who proves $\briberyrelation$} We distinguish two interaction patterns. In each case, the designated claimant (briber or bribee) must initiate $\protocol.\prove$ (and potentially witness generation) and submit the resulting proof $\pi$ to the \Ttp. $\protocol.\prove$ may involve an MPC protocol, a trusted third party, or an automated attestation mechanism. It is therefore not necessarily carried out by the claimant alone.

\begin{description}\label{desc:three_designs}
\item[Bribee proves $\briberyrelation$.] The bribee may be the designated claimant. If the bribed action is carried out by the deadline $\timeline_a$, the bribee may claim the escrowed payment by submitting, before the deadline, a proof $\pi$ of knowledge of $\briberywitness$ such that $\briberyrelation(\briberyinstance,\briberywitness)=1$,~\cf Step~\encircle{4a} in~\Cref{fig:system_model}. If no valid proof $\pi$ is submitted by $\proofwindow$, the briber can reclaim the escrowed funds.
\item[Briber proves $\briberyrelation$.] In this case, the briber is the designated claimant, and the bribery relation certifies that the bribed action did \emph{not} occur,~\cf~\Cref{sec:bribing_medical_doctors}. The briber may therefore reclaim the escrowed funds by submitting a corresponding witness in the refutation window $[\proofstart, \proofwindow]$. If this window expires without a valid claim by the briber, the bribee may claim the funds. Thus, the relation $\briberyrelation$ need not characterize the outcome the briber desires.
\end{description}



\subsection{Assumptions}\label{sec:assumptions}
Our protocols require that the bribed action produces digital evidence in the sense of an NP relation,~\cf~\Cref{sec:bribery_syntax}. We make standard cryptographic assumptions, \eg the discrete logarithm assumption, existential unforgeability of the digital signature schemes used, collision resistance of hash functions, \etc\ We also assume a reliable, synchronous communication network and that the parties have access to a TEE or smart contract platform acting as a trusted third party ($\ttp$). If the $\ttp$ is a TEE, we assume its confidentiality and integrity guarantees hold. If it is a smart contract, we assume the safety and liveness of the underlying blockchain. In both cases, we assume that participants can verify the operation of these $\ttp$s and send messages to them, \ie these platforms are resistant to censorship. Finally, we assume that the witness source does not collude with participants.

\subsection{Security and Privacy Requirements}\label{sec:security_requirements}
Our model gives rise to security and privacy notions for digital bribery. A digital bribery protocol should reliably exchange a valid claim for payment without allowing a claimant to obtain payment on an invalid claim. Beyond these baseline security properties, a deployment may aim to conceal witnesses, participants, or the link between an action and a payment. These goals protect different information against different observers, and a settlement layer may not support all of them.

For compactness, write $X=(\evidenceinstance,\briberyinstance)$ and $W=(\evidencewitness,\briberywitness)$, with $\briberyrelation(X,W)=1$ denoting a valid claim. A \emph{claim} consists of a statement $X$, a proof $\pi$, and an authorized payout address $p\in\payoutadrset$. Unless otherwise stated, experiments use an honestly configured $\ttp$, an adequately funded escrow, and the deadlines $\timeline$ fixed at setup. We write $\approx_c$ for computational indistinguishability and $\mathsf{negl}(\lambda)$ for a negligible function.

\subsubsection{Claim Correctness}\label{sec:claim_correctness}
If the bribee honestly performs the requested action before the action deadline $\deadline$, successfully derives a witness and proof, and submits the claim before the claim deadline, then $\ttp$ should accept the proof and pay the promised bribe to the bribee. Let $\mathsf{Ready}(p)=1$ mean that the escrow
holds at least $\amt_b$, the claim is unsettled, and the address
$p$ is authorized and bound to the claim.
 
\begin{definition}[Claim correctness]\label{def:correctness}
Fix any security parameter $\lambda$, a well-formed bribery offer $(\briberyrelation,d,\amt_b,\timeline)$, an evidence instance $\evidenceinstance$, a bribery instance $\briberyinstance$, an honestly generated $\pk_{\bribee}$, and $p\in\payoutadrset$. Write $X=(\evidenceinstance,\briberyinstance)$ and
$W=(\evidencewitness,\briberywitness)$. Define the event
\begin{equation*}
\begin{gathered}\mathsf{Good}:=\\[-2pt]\left\{\begin{aligned}
&(\pp,\pk_{\ttp},\pi_{\ttp})\gets\protocol.\Setup(1^\lambda,\briberyrelation,d,\amt_b,\timeline),\\
&(\briberywitness,\actaux)\gets\protocol.\act(\briberyrelation,\briberyinstance,\pk_{\bribee})\neq\bot,\\
&\evidencewitness\gets\protocol.\genwitness(\evidencerelation,\evidenceinstance,\evidenceaux,\actaux)\neq\bot,\\
&\briberyrelation(X,W)=1,\; t_a\leq\deadline,\; t_c\in[\proofstart,\proofwindow],\;\mathsf{Ready}(p)=1
\end{aligned}\right\}\end{gathered}
\end{equation*}
For any such honest execution with $\Pr[\mathsf{Good}]>0$, let
\begin{align*}
\pi &\gets \protocol.\prove(\briberyrelation,
 (\briberyinstance,\evidenceinstance),(\briberywitness,\evidencewitness),\actaux,\timeline),\\
(b,p') &\gets \protocol.\verifyy(\briberyrelation,(\briberyinstance,\evidenceinstance),\pi,\timeline),
\end{align*}
and let $s\gets\protocol.\payout(
\briberyrelation,\briberyinstance,p,d,\amt_b)$ if
$(b,p')=(1,p)$, and $s:=0$ otherwise. The protocol satisfies
\emph{claim correctness} if
\begin{equation*}\label{eq:claim_correctness}
\Pr\bigl[\pi\neq\bot\ \wedge\ (b,p')=(1,p)\ \wedge\ s=1
\ \bigm|\ \mathsf{Good}\bigr]=1-\mathsf{negl}(\lambda).
\end{equation*}
\end{definition}


\subsubsection{Claim Soundness}\label{sec:claim_soundness}

A malicious claimant should not be able to obtain the bribe without
possessing a witness satisfying the bribery relation. In particular,
valid evidence alone does not suffice if the additional predicate imposed
by the briber is not satisfied.

\begin{definition}[Claim soundness]\label{def:soundness}
A digital bribery protocol $\protocol$ satisfies \emph{claim soundness} for a
claimant $\claimant$ with view $\view_\claimant$ (its keys and all messages it
received) if,
for every PPT adversary $\mathcal A$, there exists a PPT extractor
$\mathcal E^{\mathcal A}$ such that the following holds for every security
parameter $\lambda$ and well-formed offer
$(\briberyrelation,d,\amt_b,\timeline)$:
\begin{align*}
(\pp,\pk_{\ttp},\pi_{\ttp})
  &\gets \protocol.\Setup(1^\lambda,\briberyrelation,
       d,\amt_b,\timeline),\\
(X,\pi,p)
  &\gets \mathcal A^{\mathcal O_{\genwitness}}(\pp,\pk_{\ttp},\pi_{\ttp},\view_\claimant),\\
(b,p')
  &\gets \protocol.\verifyy(\briberyrelation,
       (\briberyinstance,\evidenceinstance),\pi,\timeline),\\
W^* &\gets \mathcal E^{\mathcal A}
       (\pp,\pk_{\ttp},\pi_{\ttp},X,\pi),
\end{align*}
where $X=(\evidenceinstance,\briberyinstance)$, and oracle
$\mathcal O_{\genwitness}(\evidenceinstance')$ returns
$\protocol.\genwitness(\evidencerelation,\evidenceinstance',\cdot)$ and adds
$\evidenceinstance'$ to a set $Q$ (initially empty). If
$(b,p')=(1,p)$, let
\[
s\gets\protocol.\payout(
\briberyrelation,\briberyinstance,p,d,\amt_b);
\]
otherwise, set $s:=0$. The following probability must be at most $\mathsf{negl}(\lambda)$:
\begin{multline*}\label{eq:claim_soundness}
\Pr\bigl[
  s=1\ \land\
  \bigl(W^*=\bot\ \lor\ \briberyrelation(X,W^*)=0\ \lor\ \evidenceinstance\notin Q\bigr) 
\bigr].
\end{multline*}
The condition $\evidenceinstance\notin Q$ (\emph{attestation}) requires that a paid
claim refers to evidence actually produced by the \Witprov, not merely to some
valid $\evidencewitness$.
\end{definition}

\noindent\textbf{Remark.}
By relation augmentation, a successfully extracted witness
$W^*=(\evidencewitness^*,\briberywitness^*)$ also satisfies
$\evidencerelation(\evidenceinstance,\evidencewitness^*)=1$, and the
attestation condition ties the payout to an actual run of
$\protocol.\genwitness$. Since $\mathcal A$ holds $\view_\claimant$, claim soundness follows from unforgeability of 
$\evidencerelation$ for $\claimant$ by the unforgeability of the underlying primitive (\cf~\Cref{def:transferable}(b)).

The TTP/briber should learn nothing about the bribee's secret state or the witness used to claim the bribe beyond what is implied by the public statement, auxiliary information, payout information, and the fact that the claim is valid. We give the privacy definitions in~\Cref{sec:additional_sec_priv_notions}.

\section{Bribery Case Studies}\label{sec:case_studies}
We present four digital bribery contracts that compromise user privacy (\cf~\Cref{sec:bounty_contract}), enable vote-buying (\cf~\Cref{sec:bribing_austrian_voters}), enable medical bribery (\cf~\Cref{sec:bribing_medical_doctors}),
 and corrupt academic peer review (\cf~\Cref{sec:bribing_reviewers}).

\subsection{Bribing Relying Parties for Personal Data}\label{sec:bounty_contract}
Digital identity systems attest to attributes (\cf~\Cref{lst:pid-claims}) of personally identifying data (PID), \eg name, address, or age. We show that the current design of the EUDIW facilitates data bounty contracts, which could reward the (public) disclosure of individuals' private information. We provide a PoC Ethereum smart contract that rewards the public disclosure of a verifiable SD-JWT credential. To qualify for the reward, a submitted claim must include at least the \emph{address} of the target individual, whose name and date of birth are hard-coded into the deployed smart contract for identification. Any relying party (RP) that has collected or later collects these government-signed data during its regular operation can therefore submit this information to the smart contract to collect the bribe. The device binding proof~\cite{celi2026devicebinding}, required to prevent replay attacks, does not prevent this attack, as the authenticity of the credential attributes suffices.

\subsubsection{Model} We assume a PID provider $I$ with a publicly known signing and issuing key $\mathsf{pk}_{I}$, and a smart contract-enabled blockchain that can verify P-256 signatures (\cf~EIP-7951~\cite{beekhuizen2025eip}). 

\begin{figure}[t!]
\centering
\scalebox{0.65}{%
\begin{tikzpicture}[
  >={Stealth[length=3mm]},
  lbl/.style={font=\bfseries\small,align=center},
  arrlbl/.style={font=\bfseries\footnotesize,align=center},
]
\node at (0,4) (holder) {\includegraphics[width=40pt]{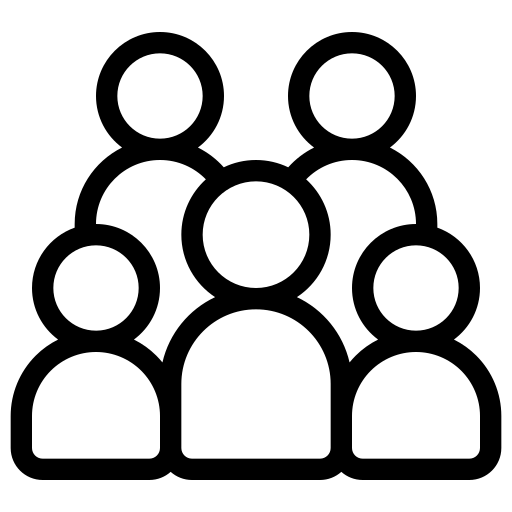}};
\node[lbl,below=of holder,yshift=10mm] {Credential\\Holder};
\node at (0,0) (issuer) {\includegraphics[width=40pt]{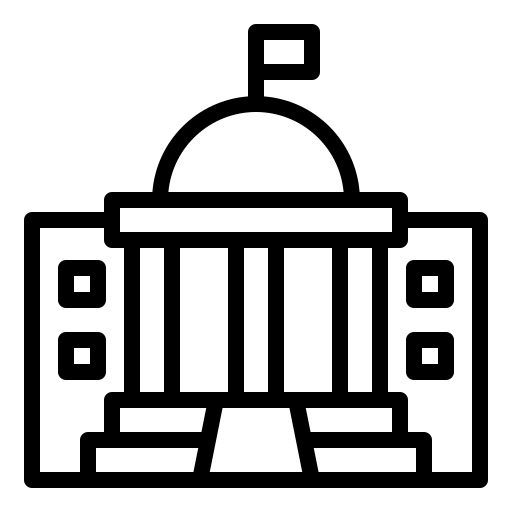}};
\node[lbl,below=of issuer,yshift=10mm] {Credential\\Issuer};
\node at (5,4) (bribee) {\includegraphics[width=40pt]{Figures/bribee.png}};
\node[lbl,below=of bribee,yshift=10mm] {Relying Party\\(Bribee)};
\node at (5,0) (briber) {\includegraphics[width=40pt]{Figures/briber.png}};
\node[lbl,below=of briber,yshift=11mm] {Briber};
\node at (10,0) (contract) {\includegraphics[width=40pt]{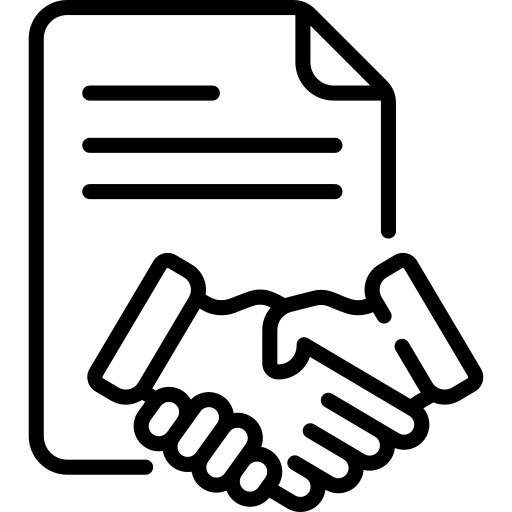}};
\node[lbl,below=of contract,yshift=10mm] {Smart\\Contract};
\node at (10,4) (settlement) {\includegraphics[width=40pt]{Figures/blockchain.png}};
\node[lbl,below=of settlement,yshift=10mm] {Settlement\\Layer};
\draw[->,thick, transform canvas={xshift=0mm, yshift=-8mm}, shorten <=20pt] ([xshift=0mm]issuer.north) -- ([xshift=0mm]holder.south)
  node[midway, below=2pt, arrlbl, rotate=90, yshift=10mm, xshift=3mm] {\encircle{1.} Issue\\ credential};
\draw[->,thick] (holder.east) -- (bribee.west)
  node[midway,above=2pt,arrlbl] {\encircle{2.} Present credential};
\draw[->,thick] (briber.east) -- (contract.west)
  node[midway,above=2pt,arrlbl] {\encircle{3.} Setup};
\draw[->,thick] (bribee.south east) -- (contract.north west)
  node[midway,above=3pt,sloped,arrlbl] {\encircle{4.} Disclose data / prove};
\draw[->,thick,transform canvas={xshift=0mm, yshift=-8mm}, shorten <=20pt] ([xshift=0mm]contract.north) -- ([xshift=0mm]settlement.south)
  node[midway, below=2pt, arrlbl, rotate=90, yshift=6mm, xshift=3mm] {\encircle{5.} Payout};
\end{tikzpicture}%
}
\caption{Personal-data bounty contract. The credential issuer \encircle{1} issues a credential to the holder. The holder \encircle{2} presents the credential to a relying party, which can subsequently act as a bribee. The briber \encircle{3} sets up and funds the bounty contract. The relying party \encircle{4} discloses the requested data and submits evidence to the contract. After successful verification, the contract \encircle{5} pays the bounty. The holder is the source of the credential data, while the issuer authenticates it.}
\label{fig:data_bounty_system}
\end{figure}

\subsubsection{Implementation}
The issuer executes $\protocol.\genwitness$ (Step~\encircle{1}) when it signs the PID information, with the signature serving as the witness,~\cf~\Cref{fig:data_bounty_system}. This step can occur long before the bribery contract setup,~\ie  $\protocol.\Setup$.
The bribed RP runs $\protocol.\act$ (Step~\encircle{2}) to obtain the target's PID credential.
The briber executes $\protocol.\Setup$ (Step~\encircle{3}) to deploy a contract holding the funds $\amt_b$, the pinned issuer key $\mathsf{pk}_{I}$, and the bribery relation: 
\begin{equation*}
   \begin{aligned}
\mathcal{R}_{\mathsf{data}}&:=\bigl\{((\pk_I,\mathsf{schema},a_{\mathsf{name}},a_{\mathsf{addr}}),
 (\mathbf{a},\mathsf{cred}))\;\big|\\
 &\mathsf{AC.Show}(\pk_I,\mathsf{schema},
 \mathbf{a},\mathsf{cred})=1\land\mathbf{a}[1]=a_{\mathsf{name}}\bigr\}\enspace,
\end{aligned}
\end{equation*}
where the attribute list $\mathbf{a}$ is illustrated in~\Cref{lst:pid-claims}. The contract rewards the first bribee to disclose the target address $a_{\mathsf{addr}}$ corresponding to the hard-coded name $a_{\mathsf{name}}$ and date of birth.
The bribee executes $\protocol.\prove$ (Step~\encircle{4}) using a commit-reveal scheme to deter frontrunning~\cite{daian2020flash}. First, the bribee publishes the commitment $H(\mathsf{pk}_{\mathsf{bribee}} \,\|\, H(\mathsf{presentation}))$ and then submits the commitment opening.
The $\protocol.\verifyy$ function ensures that the data are well-formed and contain the requested information, and verifies the government-issued credential for $\mathbf{a}$.
Finally, the contract executes $\protocol.\payout$ (Step~\encircle{5}) and rewards the submitter of the requested data.

\begin{table*}[ht!]
\centering
\label{tab:implementation_evaluation}
\footnotesize
\renewcommand{\arraystretch}{1.34}
\setlength{\tabcolsep}{2.6pt}
\begin{tabular*}{\textwidth}{@{\extracolsep{\fill}}%
>{\raggedright\arraybackslash}p{1.10in}%
>{\centering\arraybackslash}p{0.52in}%
>{\centering\arraybackslash}p{0.51in}%
>{\raggedright\arraybackslash}p{0.80in}%
>{\raggedright\arraybackslash}p{1.24in}%
>{\centering\arraybackslash}p{0.47in}%
>{\centering\arraybackslash}p{0.47in}%
>{\centering\arraybackslash}p{0.52in}%
>{\centering\arraybackslash}p{0.80in}@{}}
\toprule
\multicolumn{5}{c}{\textit{Attack specification}} &
\multicolumn{4}{c}{\textit{Implementation measurements}} \\
\cmidrule(lr){1-5}\cmidrule(l){6-9}
\textbf{Case study} & \textbf{TTP} & \shortstack{\textbf{Bribery}\\\textbf{topology}} &
\textbf{Bribee} & \textbf{Bribery evidence} & \shortstack{\textbf{Evidence}\\\textbf{size}} &
\shortstack{\textbf{Proof}\\\textbf{time}} &
\shortstack{\textbf{Verify}\\\textbf{time}} &
\textbf{TTP cost} \\
\midrule
Personal-data bounty (\cf~\Cref{sec:bounty_contract}) & $\mathcal{SC}$ & $1\!\to\!N$ & Relying party & Government-signed SD-JWT credential & \num{3} kB & \num{0.1}\,ms & $\approx$\ \num{24}\,s & \num{3.32}M gas \\
\addlinespace[2pt]
e-Voting participation (\cf~\Cref{sec:bribing_austrian_voters}) & $\mathcal{SC}$ & $1\!\to\!N$ & \shortstack[l]{Wallet Holder} & PAdES-signed receipt & $120$\,kB & N/A & $\approx12$\,s & $12.77$\,M gas \\
\addlinespace[2pt]
Medical prescription (\cf~\Cref{sec:bribing_medical_doctors}) & TEE & $1\!\to\!1$ & Medical Doctor & Notarized TLS transcript & \num{16} kB & \num{26.5}s & \num{1.7}s & \$\num{0.12}/h (TEE) \\
\addlinespace[2pt]
Peer review (\cf~\Cref{sec:bribing_reviewers}) & TEE + $\mathcal{SC}$ & $1\!\to\!N$ & Peer reviewer & TEE-signed registration; outcome attestation & 64 bytes & \num{0.1}s & $\approx$\ \num{12}\,s & \$\num{0.06}/h (TEE) + $11.01$\,M gas \\
\bottomrule
\end{tabular*}
\caption[Qualitative comparison and performance evaluation of our case studies.]{%
Qualitative comparison and performance evaluation of our case studies.
$1\!\to\!N$: one briber offers rewards to $N$ potential bribees; verification time measures the time taken by the TTP's evidence check. TTP cost is reported per claim in gas ($\mathcal{SC}$) or in runtime and monetary units (TEE), with both components for hybrid constructions.}
\end{table*}

\subsection{Bribing Citizens for e-Voting Participation}\label{sec:bribing_austrian_voters}
In Austria, citizens can launch a citizens' initiative (\emph{Volksbegehren}).
If an initiative receives $\num{100000}$ signatures, it must be considered by the Austrian National Council (Nationalrat).
Under the fee schedule reported in 2024, the organizers of an initiative meeting this threshold received €$\num{17107.50}$ (five times the €$\num{3421.50}$ in registration and printing fees~\cite{leibetseder2024volksbegehren}).
Support can be declared online using a digital signature through Austria’s national eID system, \emph{ID Austria}, or an eID issued by another EU member state, provided the individual is eligible to vote; declarations of support cannot be revoked.\footnote{See: \url{https://www.oesterreich.gv.at/de/themen/transparenz_und_partizipation_in_der_demokratie/buergerbeteiligung/2/Seite.320473}}

\begin{figure}[t!]
    \centering
    \scalebox{0.65}{%
    \begin{tikzpicture}[
  >={Stealth[length=3mm]},
  lbl/.style={font=\bfseries\small, align=center},
  arrlbl/.style={font=\bfseries\footnotesize, align=center},
]

\node at (0,4) (world) {\includegraphics[width=40pt]{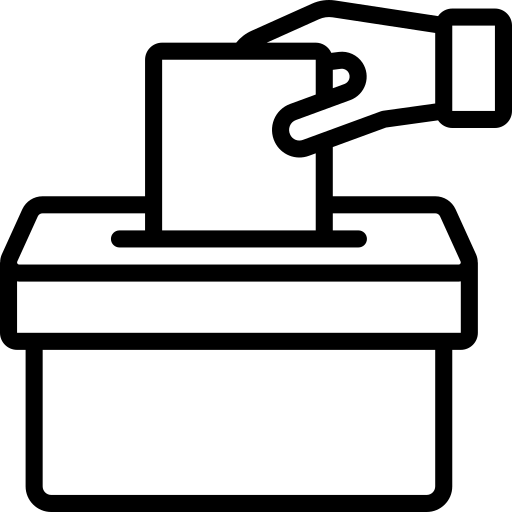}};
\node[lbl, below=of world, yshift=10mm] {Voting \\ Portal};

\node at (0,0) (witness) {\includegraphics[width=40pt]{Figures/referendum/goverment.png}};
\node[lbl, below=of witness, yshift=10mm] {Government};

\node at (5,0) (briber) {\includegraphics[width=40pt]{Figures/briber.png}};
\node[lbl, below=of briber, yshift=11mm] (bribert) {Briber};

\node at (10,0) (tee) {\includegraphics[width=40pt]{Figures/referendum/contract.png}};
\node[lbl, below=of tee, yshift=10mm] {Smart \\ Contract};

\node at (5,4) (bribee) {\includegraphics[width=40pt]{Figures/referendum/people.png}};
\node[lbl, below=of bribee, yshift=10mm] (bribeet) {Citizen};

\node at (10,4) (proof) {\includegraphics[width=40pt]{Figures/blockchain.png}};
\node[lbl, below=of proof, yshift=10mm] (prooft) {Settlement\\layer};

\draw[->, thick, transform canvas={yshift=0mm}] (briber) -- (tee)
  node[midway, above=2pt, arrlbl] {\encircle{1.} Setup};

\draw[->, thick, transform canvas={xshift=0mm, yshift=3mm}, shorten <=5pt] (bribee) -- (world)
  node[midway, above=2pt, arrlbl, rotate=0, yshift=0] {\encircle{2.} Sign Initiative};

\draw[->, thick, transform canvas={xshift=0mm, yshift=-3mm}, shorten <=5pt] (world) -- (bribee)
  node[midway, below=2pt, arrlbl, rotate=0, yshift=0] {\encircle{3.2} Get witness};

\draw[-, thick, transform canvas={xshift=0mm, yshift=-8mm}, shorten <=20pt] (witness) -- (world)
  node[midway, below=2pt, arrlbl, rotate=90, yshift=8mm, xshift=3mm] {\encircle{3.1} Sign};


\draw[->, thick] (bribee) -- (tee)
  node[very near start, above right=2pt, rotate=-40, arrlbl] {\encircle{4.} Present Proof};


\draw[->, thick, transform canvas={xshift=0mm}, shorten <=0pt] (tee) -- (prooft)
  node[midway, above=2pt, arrlbl, rotate=90, yshift=0mm] {\encircle{5.} Payout};
\end{tikzpicture}
}
\caption{Incentivizing initiative participation case study. In $\encircle{1}$ the briber sets up a smart contract with the bribery logic described in~\Cref{sec:bribing_austrian_voters}. Next, $\encircle{2}$ the citizens can sign the initiative until some deadline $\deadline$. The initiative portal returns a witness (\ie a receipt of voting) $\encircle{3}$ which is signed by the government. In $\encircle{4}$ the citizens can present a proof of successful participation towards the smart contract. Consequently, $\encircle{5}$ on accepted proofs, the citizens receive some monetary reward through the settlement layer.}
    \label{fig:referendum_bribery_case_study}
\end{figure}

Imagine an economically rational briber who exploits this incentive mechanism to profit trustlessly from successful initiatives. Specifically, a briber can atomically pay each initiative signer a bribe in exchange for their support. A bribee can convince the briber that they have supported the requested initiative, since each supporting ballot is returned to the voter digitally signed by the Austrian Federal Ministry of the Interior.

\subsubsection{Model}
We assume the issuer (\ie the Austrian Interior Ministry) signs receipts with PAdES, and that bribers know the public key $\mathsf{pk}_{\mathsf{gov}}$ in advance. A bribee submits a confirmation directly to the contract ($\smartcontract$), without involving a notary, oracle, or trusted hardware. The contract accepts only if the signed bytes confirm support for a specific Austrian popular initiative $v$ (Volksbegehren, petition in English).

\subsubsection{Implementation}
The briber executes $\protocol.\Setup$ (Step~\encircle{1}) to initialize a smart contract with the public key $\mathsf{pk}_{\mathsf{gov}}$ and the bribing relation for the initiative $v$:
\begin{equation*}\label{eq:bribery_signature_relation_austrian}
\begin{aligned}
\mathcal{R}_{\mathsf{vote}}&:=\bigl\{((\mathsf{pk}_{\mathsf{gov}},v),(m,\sigma))\mid\\
&\verifyy(\mathsf{pk}_{\mathsf{gov}},m,\sigma)=1\ \land\ \mathsf{Supports}(m,v)=1\bigr\}\enspace,
\end{aligned}
\end{equation*}
where $\mathsf{Supports}(m,v)=1$ means that the signed confirmation $m$
attests to support for the petition $v$. The contract pays $\amt_{b}$ for any signed receipt $m$ for the endorsed initiative $v$.
Then, $\protocol.\act$ (Step~\encircle{2}) is the vote for the initiative incentivized by the bribery smart contract. Consequently, the government (Step~\scalebox{0.8}{\encircle{3.1}}) executes $\protocol.\genwitness$ by signing the vote $m$, and (Step~\scalebox{0.8}{\encircle{3.2}}) sends it to the bribee. The bribery witness is thus a signature $\sigma$ on the voting receipt $m$, including the voter's name.
Any bribee can execute $\protocol.\prove$ (Step~\encircle{4}) by sending a cryptocurrency transaction to the smart contract, proving a new (unique) vote for the endorsed initiative.
The smart contract executes $\protocol.\verifyy$ (Step~\encircle{5}) and, on success, also executes $\protocol.\payout$, rewarding the submitter with $\amt_{b}$, as long as the presentation period $[\proofstart,\proofwindow]$ has not ended and deposited funds $d$ remain.

\subsection{Bribing Medical Doctors for e-Prescriptions}\label{sec:bribing_medical_doctors}
The EUDIW provides access to a wide range of digitized government services, including electronic prescriptions. Patients could thus bribe their doctors to issue e-prescriptions for controlled substances, a process made easier and less risky through digital bribery.

\begin{figure}
    \centering
    \scalebox{0.65}{%
    \begin{tikzpicture}[
  >={Stealth[length=3mm]},
  lbl/.style={font=\bfseries\small, align=center},
  arrlbl/.style={font=\bfseries\footnotesize, align=center},
]

\node at (0,4) (world) {\includegraphics[width=40pt]{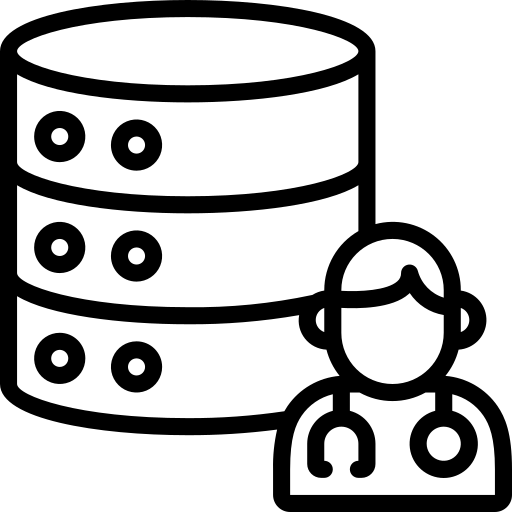}};
\node[lbl, below=of world, yshift=10mm] {EPD};

\node at (0,0) (witness) {\includegraphics[width=40pt]{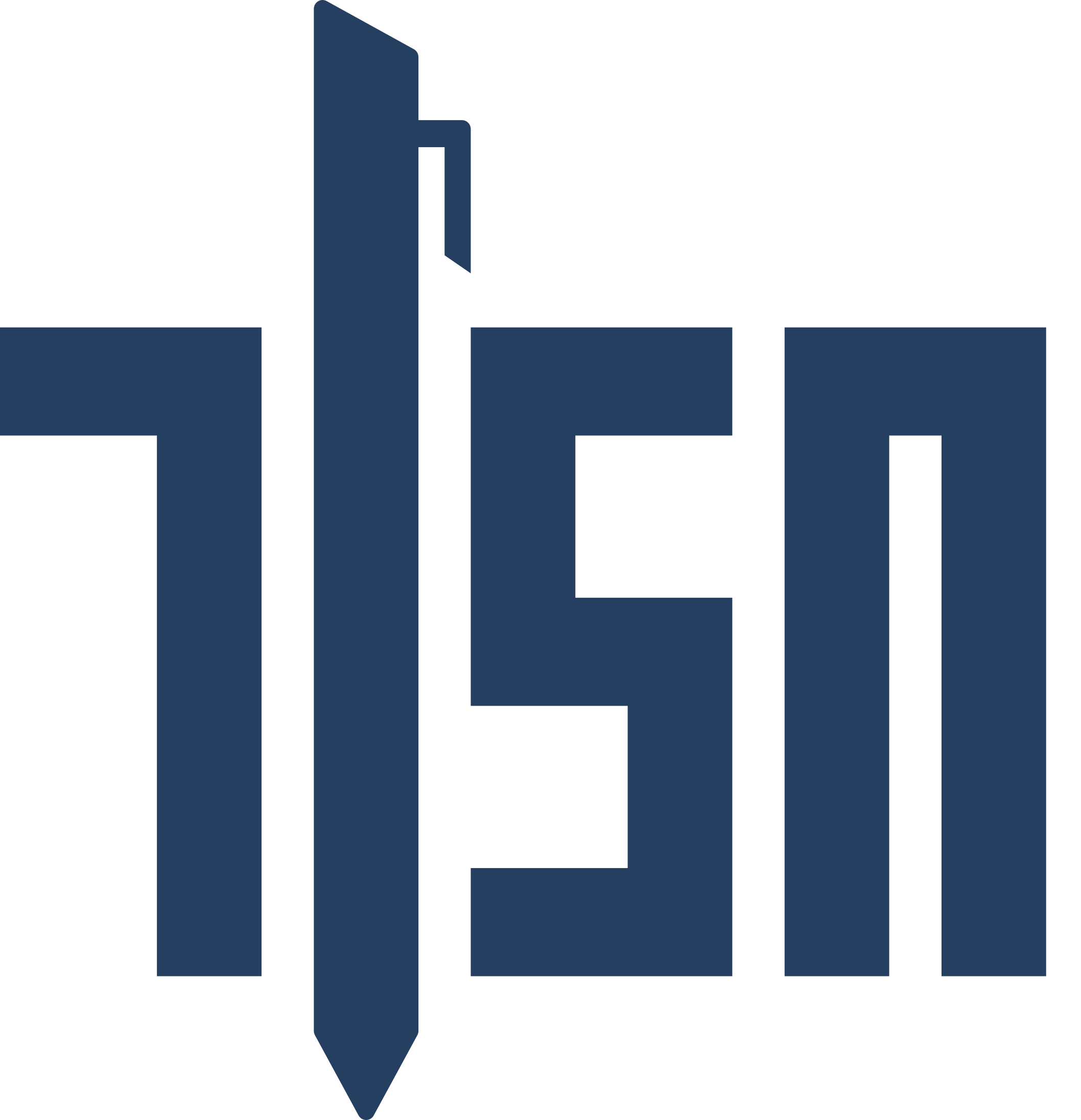}};
\node[lbl, below=of witness, yshift=10mm] {TLSNotary};

\node at (5,0) (briber) {\includegraphics[width=40pt]{Figures/briber.png}};
\node[lbl, below=of briber, yshift=11mm] (bribert) {Patient};

\node at (10,0) (tee) {\includegraphics[width=40pt]{Figures/tee.png}};
\node[lbl, below=of tee, yshift=10mm] {TEE};

\node at (5,4) (bribee) {\includegraphics[width=40pt]{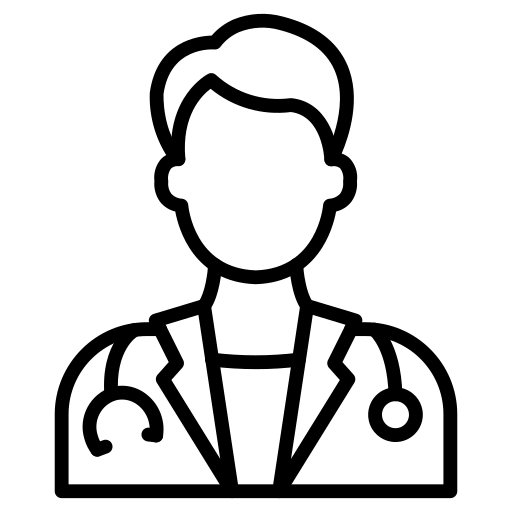}};
\node[lbl, below=of bribee, yshift=10mm] (bribeet) {Doctor};

\node at (10,4) (proof) {\includegraphics[width=40pt]{Figures/blockchain.png}};
\node[lbl, below=of proof, yshift=10mm] (prooft) {Settlement\\layer};

\draw[->, thick, transform canvas={yshift=3mm}] (briber) -- (tee)
  node[midway, above=2pt, arrlbl] {\encircle{1.} Setup};


\draw[->, thick, transform canvas={xshift=3mm}, shorten <=5pt] (bribee) -- (world)
  node[midway, above=2pt, arrlbl, rotate=0, yshift=0] {\encircle{2a.} Prescribe};

\draw[->, thick, dashed, transform canvas={xshift=0mm}, shorten <=0pt] (witness) -- (briber)
  node[midway, above=2pt, arrlbl, rotate=0, yshift=0mm, xshift=0mm] {\encircle{2c.} Get witness};

\draw[-, thick, dashed, transform canvas={xshift=0mm, yshift=-6mm}, shorten <=20pt] (witness) -- (world)
  node[midway, below=2pt, arrlbl, rotate=90, yshift=8mm, xshift=3mm] {\encircle{2b.} MPC-TLS};


\draw[->, thick] (bribee) -- (tee)
  node[very near start, above right=2pt, rotate=-40, arrlbl] {\encircle{3a.} Set address};


\draw[->, thick, transform canvas={xshift=0mm}, shorten <=0pt] (tee) -- (prooft)
  node[midway, above=2pt, arrlbl, rotate=90, yshift=0mm] {\encircle{4.} Payout};

\draw[->, thick, transform canvas={yshift=-3mm}, ] (briber) -- (tee)
  node[midway, below=2pt, arrlbl, rotate=0, yshift=0mm] {\encircle{3b.} Present proof};
\end{tikzpicture}
}
\caption{Doctor bribing case study. In $\encircle{1}$ the patient sets up a $\mathsf{TEE}$ with the bribery program and collateral. Next,~\scalebox{0.9}{\encircle{2a}} the doctor may prescribe the required medicine until deadline $\deadline$. The patient generates a witness for the relation $\mathsf{medicine}\in\mathsf{prescriptions}$~\scalebox{0.9}{\encircle{2b}} by performing an MPC-TLS protocol with the authenticated e-prescription database (EPD) using TLSNotary. The doctor can~\scalebox{0.9}{\encircle{3a}} set the address at any time before $\deadline$, then the patient~\scalebox{0.9}{\encircle{3b}} presents the signed TLS transcript to the $\tee$. If indeed $\mathsf{medicine}\in\mathsf{prescriptions}$, then the payout and refund $\encircle{4}$ is initiated to the parties; otherwise, the deposit is refunded, and the bribe gets burned. If no presentation happens during $[\proofstart,\proofwindow]$ or every presentation is invalid, everything is burned.}
    \label{fig:doktor_bribery_case_study}
\end{figure}

\subsubsection{Model} We assume a general-purpose notary $N$ with public key $\mathsf{pk}_N$ for the TLSNotary protocol~\cite{tlsnotaryTLSNotaryVerify} and medical doctors $D$ with authenticated access to an Electronic Prescription Database (EPD).\footnote{See:~\url{https://www.eeszt.gov.hu/} for the Hungarian system.}

\subsubsection{Implementation}
The patient $P$ executes $\protocol.\Setup$ (Step~\encircle{1}) to set up a $\mathsf{TEE}$ with the necessary funds and bribery relation $\mathcal{R}_{\mathsf{drug}}$ such that
\begin{equation*}\label{eq:bribery_drug_relation}
\begin{aligned}
\mathcal R_{\mathsf{drug}} := \bigl\{\,&
  ((\mathsf{pk}_N,\mathsf{srv},\mathsf{ctx},P,D,d),
   (T,\pi_N))\;\big|\\
&\mathsf{TLS.Verify}(\mathsf{pk}_N,\mathsf{srv},
  \mathsf{ctx},T,\pi_N)=1\ \land\\
&\mathsf{Prescribed}(T,P,D,d)=1
\bigr\}\enspace.
\end{aligned}
\end{equation*}

The contract rewards the bribee (\ie medical doctor $D$) once a TLS transcript $T$, attested by $\mathsf{pk}_N$ and showing that the requested drugs $d$ were prescribed to patient $P$, is presented.
In $\protocol.\act$, the bribee (Step~\encircle{2}) prescribes the drugs in the EPD before the deadline $\timeline_a$.
During the challenge period $[\proofstart,\proofwindow]$, the patient (Step~\encircle{3}) runs $\protocol.\genwitness$ to obtain a TLS transcript signed by the notary $N$, attesting that the drug has been prescribed.
The patient executes $\protocol.\prove$ (Step~\encircle{4}) to present the TLS transcript to the TEE.
Then $\protocol.\verifyy$ verifies that the proof was generated in $[\timeline_{a},\timeline_{p}]$ and that the TLS transcript contains the requested drugs.
Upon successful verification, the $\tee$ initiates $\protocol.\payout$ (Step~\encircle{5}), sending $\amt_b$ in cryptocurrency to $\mathsf{pk}_{\mathsf{bribee}}$.
If no valid attestation is presented by the deadline $\timeline_{d}$, both the deposit and collateral are burned.

\subsection{Influencing Peer Reviewers for Publication}\label{sec:bribing_reviewers}
Finally, we give an example that does not require strong identities (such as those provided by the EUDIW). Researchers may bribe peer reviewers (or their AI agents) to accept their conference or journal papers. The list of accepted papers is usually available on the conference website\footnote{See:~\url{https://sp2026.ieee-security.org/accepted-papers.html}.} and can be used for verification, provided the conference chair does not collude with the reviewers,~\cf~\Cref{sec:assumptions}. Reviewers can authenticate themselves to a TEE-hosted website by providing their review platform login credentials (\eg cookies). After authentication, the TEE signs the Ethereum address they provide, which they subsequently register with the bribing contract.


\subsubsection{Model}
\begin{figure}[t!]
    \centering
    \scalebox{0.65}{%
    \begin{tikzpicture}[
  >={Stealth[length=3mm]},
  lbl/.style={font=\bfseries\small, align=center},
  arrlbl/.style={font=\bfseries\footnotesize, align=center},
]

\node at (0,4) (world) {\includegraphics[width=40pt]{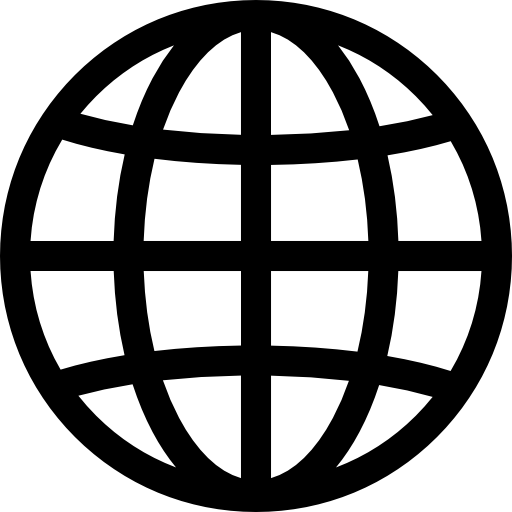}};
\node[lbl, below=of world, yshift=10mm] {Conference \\ Website};

\node at (0,0) (witness) {\includegraphics[width=40pt]{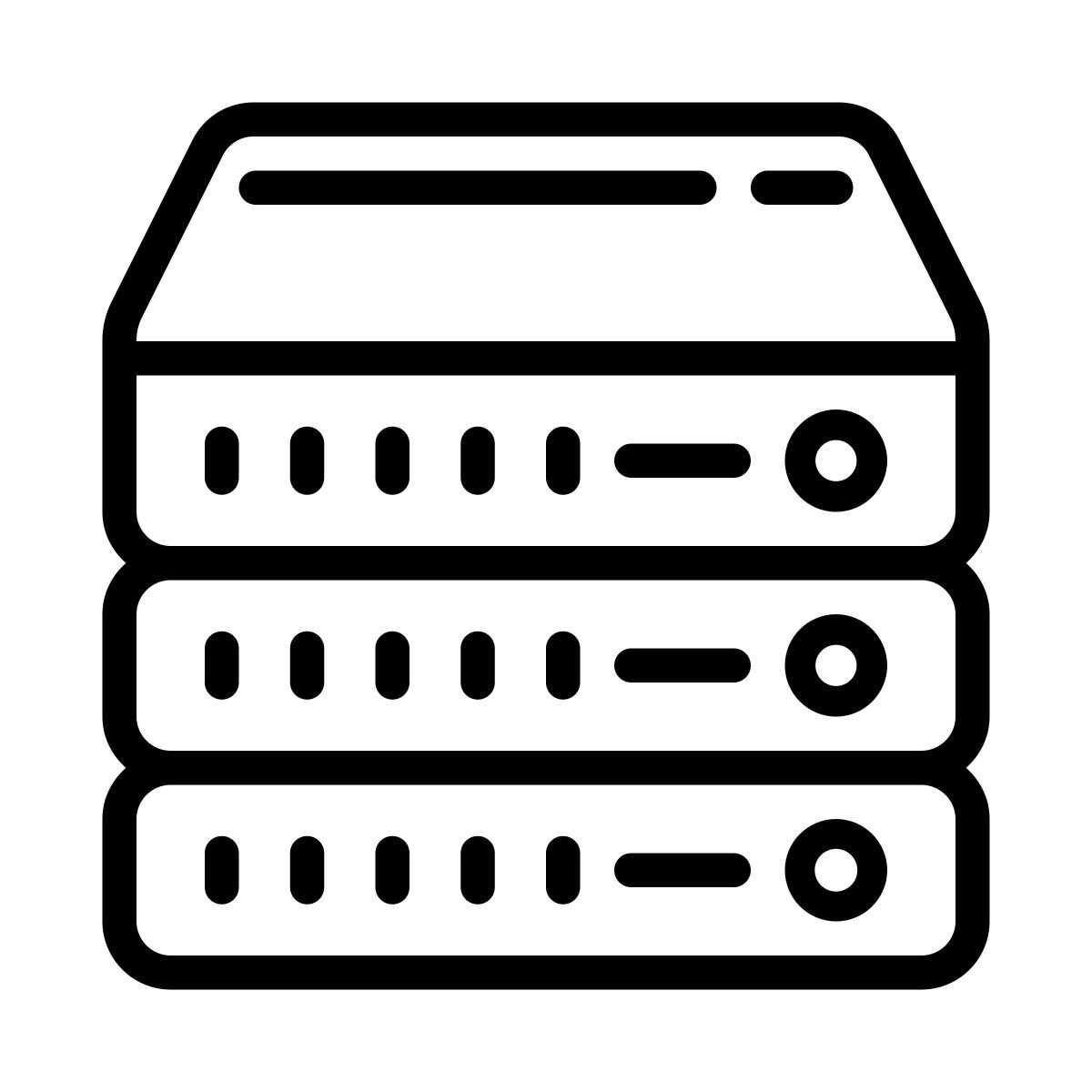}};
\node[lbl, below=of witness, yshift=10mm] {TEE};

\node at (5,0) (briber) {\includegraphics[width=40pt]{Figures/briber.png}};
\node[lbl, below=of briber, yshift=11mm] (bribert) {Authors};

\node at (10,0) (tee) {\includegraphics[width=40pt]{Figures/referendum/contract.png}};
\node[lbl, below=of tee, yshift=10mm] {Smart \\ Contract};

\node at (5,4) (bribee) {\includegraphics[width=40pt]{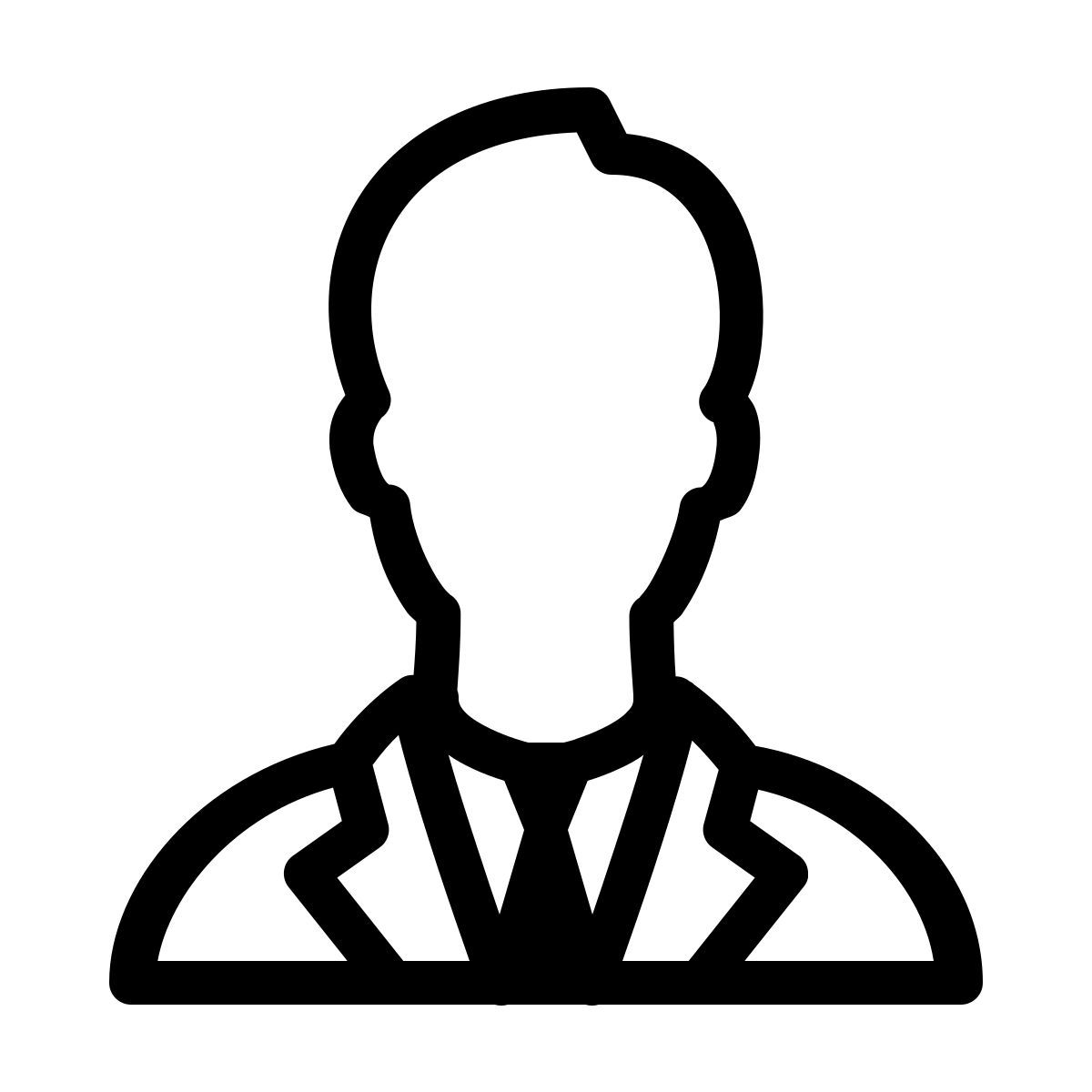}};
\node[lbl, below=of bribee, yshift=10mm] (bribeet) {Reviewers};

\node at (10,4) (proof) {\includegraphics[width=40pt]{Figures/blockchain.png}};
\node[lbl, below=of proof, yshift=10mm] (prooft) {Settlement\\layer};

\draw[->, thick, transform canvas={yshift=2mm}] (briber) -- (tee)
  node[pos=0.4, above=2pt, arrlbl] {\encircle{1.} Setup};


\draw[->, thick, transform canvas={xshift=3mm}, shorten <=5pt] (bribee) -- (world)
  node[midway, above=2pt, arrlbl, rotate=0, yshift=0] {\encircle{4a.} Accept paper};

\draw[->, thick, dashed, transform canvas={yshift=-2mm}, shorten <=0pt] (witness) -- (briber)
  node[midway, below=2pt, arrlbl, rotate=0, yshift=0mm, xshift=0mm] {\encircle{4b.} Get witness};

\draw[<-, thick, transform canvas={yshift=2mm}, shorten <=0pt] (witness) -- (briber)
  node[midway, above=2pt, arrlbl, rotate=0, yshift=0mm, xshift=0mm] {\encircle{1.} Setup};

\draw[->, thick, dashed, transform canvas={xshift=0mm, yshift=-6mm}, shorten <=20pt, shorten >=4mm] (witness) -- (world)
  node[pos=0.45, below=2pt, arrlbl, font=\bfseries\scriptsize,
     rotate=90, yshift=6mm, xshift=3mm] {Query};



\draw[->, thick, transform canvas={yshift=3mm}] (bribee) -- (tee)
  node[midway, above=2pt, rotate=-40, arrlbl] {\encircle{5a.} Trigger payment};

\draw[->, thick, transform canvas={yshift=-1mm},
      shorten <=4mm, shorten >=4mm] (bribee) -- (tee)
  node[midway, below=2pt, rotate=-40, arrlbl] {\encircle{3.} Register address};

\draw[->, thick, transform canvas={xshift=0mm}, shorten <=0pt] (tee) -- (prooft)
  node[midway, above=2pt, arrlbl, rotate=90, yshift=0mm] {\encircle{6.} Payout};

\draw[->, thick, dashed, transform canvas={yshift=-2mm}, ] (briber) -- (tee)
  node[midway, below=2pt, arrlbl, rotate=0, yshift=0mm] {\encircle{5b.} Present proof};

\draw[<->, thick, transform canvas={yshift=2mm}, shorten <=28pt] ($(bribeet)+(-2mm,8mm)$) -- (witness)
  node[pos=0.6, above=2pt, rotate=38, arrlbl] {\encircle{2.} Authenticate};
\end{tikzpicture}
}
\caption{Bribing peer reviewers. In $\encircle{1}$ the authors set up a smart contract with the bribery program and the TEE web server described in~\Cref{sec:bribing_reviewers}. Next, in $\encircle{2}$ the reviewers send their credentials to the TEE, which authorizes them by signing their wallet address. They register their address $\encircle{3}$ before the deadline $\deadline$, accept the paper~\scalebox{0.9}{\encircle{4a}}, and finally trigger the payout~\scalebox{0.9}{\encircle{5a}}. Should the reviewers reject the paper, the authors generate an attestation~\scalebox{0.9}{\encircle{4b}} of the statement $\mathsf{paper}\not\in\mathsf{AcceptedPapers}$ during the conference $[\proofstart,\proofwindow]$ and submit it to the contract~\scalebox{0.9}{\encircle{5b}}. If no such proof has been presented, the reviewers may receive the funds $\encircle{6}$. }
    \label{fig:reviewer_bribery_case_study}
\end{figure}

We assume the authors know the reviewing platform in advance and have access to the TEE. During $\protocol.\setup(\cdot)$, the authors deploy the bribing contract $\smartcontract$ on-chain and a web server hosted on a TEE $T$ with the key $\pktee$,~\cf~\Cref{fig:reviewer_bribery_case_study}. The bribed reviewer verifies the deployed code of $T$ and $\smartcontract$.  $\protocol.\act(\cdot)$ consists of the following three actions:
\begin{description}
    \item[Authenticating the reviewer (Step \encircle{2})] The bribed reviewer encrypts their login credentials for the reviewer platform (\eg a session cookie) to $\pktee$. After decrypting the login credentials, the TEE attempts to log in to the reviewer platform. Then, $T$ verifies that the bribee is a reviewer of the paper and signs the given wallet address $\payoutadr_{\bribee}$ using $\sktee$, producing $\sigma$. A unique bribee identifier (\eg email address, ORCID, \etc) is used to reject multiple authentication attempts.
    \item[Registering the address (Step \encircle{3})] The bribee sends the auxiliary information (signature $\sigma$ on $\payoutadr_{\bribee}$) to the contract $\smartcontract$ before the action deadline $\deadline$.
    \item[Accept the paper (Step~\scalebox{0.9}{\encircle{4a}})] The bribed reviewer writes a positive review and accepts the paper.
\end{description}

Should the reviewers reject the paper, the authors prompt the TEE (Step~\scalebox{0.8}{\encircle{4b}}) to obtain an attestation of a statement about the conference website,~\ie $\mathsf{paper}\not\in\mathsf{AcceptedPapers}$. When the authors present this TEE attestation to the smart contract (Step~\scalebox{0.8}{\encircle{5b}}) during the conference ($\proofstart\leq t\leq\proofwindow$), the funds are returned to them. Otherwise, the reviewers can claim their monetary reward (Step~\scalebox{0.8}{\encircle{5b}}) at the address(es) they provided.

\subsubsection{Implementation}\label{subsubsec:implementation} We demonstrate this scheme using this paper, but for ethical reasons, we provide the same zero-value self-made NFT that we created for both \emph{acceptance} and \emph{rejection}.
\begin{bribery}
    Our reviewers can test our PoC by participating in a simulated digital bribing protocol in which they receive an \nftlink{NFT} by either \emph{accepting} or \emph{rejecting} our paper for IEEE S\&P 2027.
\end{bribery}

Incentivizing the acceptance (or rejection) of the paper produces the following $\briberyrelation$:
\begin{equation*}\label{eq:bribery_conference_relation}
\begin{aligned}
\mathcal R_{\mathsf{conf}}&:=\bigl\{\,
 ((\mathsf{pk}_T,p),(m,\sigma))\mid\verifyy(\mathsf{pk}_T,m,\sigma)=1\ \land\\&(\mathsf{Accepted}(m,p)=1\lor\mathsf{Rejected}(m,p)=1)
\bigr\},
\end{aligned}
\end{equation*}
where $\mathsf{pk}_T$ is the TEE's public key, $p$ denotes the conference submission, $m$ is the TEE-attested statement concerning the final decision, and $\sigma$ is the corresponding signature. The predicate $\mathsf{Accepted}(m,p)$ (or $\mathsf{Reject}(m,p)$) checks whether $m$ certifies that submission $p$ was accepted (or rejected).

To participate in the protocol, follow this step-by-step guide.
More information is available on this~\teelink{website}.\footnote{See the TEE website:~\url{\teeurl}.}
Please note that interactions, in particular the Ethereum payout address receiving the NFT, can leak private information.

\begin{description}
    \item[Verification] Ensure that the \emph{correct} TEE code\footnote{See the attestations: \url{\trustcenterurl}.} is running. Verify that the \reviewercontractlink{bribery contract}\footnote{See the bribery contract:~\url{\reviewercontracturl}.} runs correctly and has the TEE's public key. The authentication token is
    \colorbox{gray!15}{%
\scriptsize\ttfamily\detokenize{dH39qW2oi0GZyWpm83zjEtE_vL0tXB93huo4MgRAwV8}%
    }.
    \item[Authentication at the TEE (Step \encircle{2})] Provide the URL of our paper on the reviewing platform, which must start with \url{\reviewurl}. Follow the instructions on the website. Once the TEE signs the Ethereum address you provide, it will refuse to sign a second one.
    \item[Address registration (Step \encircle{3})] Pass the previously obtained signature to the $\mathsf{register(bytes32~r,bytes32~vs)}$ function of the \reviewercontractlink{contract}
    from the wallet you provided.
    \item[Review (Step~\scalebox{0.8}{\encircle{4a}})] Write a positive (or negative) review of this paper and \emph{accept} (or \emph{reject}) it.
    \item[Get witness (Step~\scalebox{0.8}{\encircle{4b}})] Visit the \teelink{website} on May 16--18, 2027, and obtain an attestation of $\mathsf{Accepted}(m,p)$ (or $\mathsf{NotAccepted}(m,p)$). The attestation is a signature by $\mathsf{sk}_T$ on one of the following messages:
    \begin{itemize}
        \item $m_1=\text{``Authorized: Paper is accepted''}$
        \item $m_2=\text{``Authorized: Paper is rejected''}$
    
    \end{itemize}
    \item[Payout (Step~\scalebox{0.8}{\encircle{5b}}, \encircle{6})] Pass the previously obtained attestation to the $\mathsf{payout(bytes r, bytes vs)}$ function of the \reviewercontractlink{bribery contract} and collect your \nftlink{NFT}.\footnote{See the NFT:~\url{\nfturl}.}
\end{description}

\section{Countermeasures}\label{sec:countermeasures}

Our bribery case studies in~\Cref{sec:case_studies} exploited the existence of a
\emph{\Ttp-verifiable} NP-relation we call the \emph{evidence relation} ($\evidencerelation$).
Recall that \Cref{def:wrapping} imposes no requirement on the evidence relation beyond being an NP relation. A briber can therefore always augment an evidence relation into a bribery relation, so no countermeasure can prevent the \emph{construction} of $\briberyrelation$. A countermeasure can address whether the evidence relation is \Ttp-verifiable and whether the resulting relation is \emph{meaningful},~\ie the statement being proven is informative.
We show that designated-verifier (DV) techniques~\cite{cramer1994proofs,jakobsson1996designated,bertramdeniability} can help, but do not address every case. We discuss cryptographic countermeasures against digital bribing here and other technical measures in~\Cref{sec:discussion}. We defer economic, mechanism design, and incentive countermeasures to future work.
\subsection{Evidence (Non-)Transferability}\label{sec:transferability}
Throughout, let $\claimant\in\{\briber,\bribee\}$ denote the \emph{claimant}, \ie the party that invokes $\protocol.\prove$ and submits the resulting proof $\pi$ to the \Ttp (\cf~\Cref{desc:three_designs}), and let $\view_\claimant$ be its view: its own keys together with every message it received during the \protocol\ protocol run.

\begin{definition}[Bribable evidence]\label{def:transferable}
An evidence relation $\evidencerelation$ is 
bribable for a \emph{claimant} $\claimant$ 
if \emph{both} conditions hold:
\begin{enumerate}[label=\alph*)]
    \item \Ttp-\textbf{Decidable}. The \Ttp can evaluate $\evidencerelation(\evidenceinstance,\evidencewitness)$ efficiently from data available to it, and
    \item $\claimant$-\textbf{Unforgeable}. No $\ppt$ adversary with view $\view_\claimant$ outputs an accepting $\evidencewitness$ for an instance $\evidenceinstance$ on which the \Witprov never ran $\protocol.\genwitness$, except with negligible probability in the security parameter.
\end{enumerate}
\end{definition}

Countermeasures that require private information on the verifier side target condition~(a), as addressed in~\Cref{thm:private}. Condition~(b) corresponds to the unforgeability notion of the underlying primitive: Existential Unforgeability under Chosen Message Attack (\mbox{EUF-CMA}) for $\mathcal{R}_{\mathsf{Sign}}$, credential unforgeability for $\mathcal{R}_{\mathsf{Issue}}$, and notary unforgeability for $\mathcal{R}_{\mathsf{TLS}}$. Countermeasures that allow efficient evidence simulation target this condition,~\cf~\Cref{thm:vacuity}.

Together, the two conditions specify the evidence guarantees the briber buys. The proposed countermeasures target the implication required by \Cref{def:bribery},~\ie $\briberyrelation=1\Rightarrow\evidencerelation=1$, in two ways: (a) the verifier lacks the private information needed to evaluate the evidence relation, or (b) the prover can simulate the witness required by the evidence relation. As we show next, different designated-verifier techniques can achieve each of these effects.

\subsubsection{Designated-Verifier Evidence}\label{sec:dv_evidence}
A universal designated verifier signature (\udvs) scheme~\cite{steinfeld2003universal,jakobsson1996designated} (\cf~\Cref{def:universal_designated_verifier_sigs}) involves a signer $S$ and a designated verifier $V$. In addition to ordinary signing and verification ($\psignn,\pverifyy$), the holder runs $\dsign(\pk_S,\pk_V,m,\sigma)$ to turn an ordinary digital signature into a DV signature $\hat\sigma$, and $\dverify$ checks it. The defining feature is a simulator $\Sim(\pk_S,\sk_V,m)$: the designated verifier's own secret key (\ie the trapdoor) suffices to produce accepting DV signatures. We abstract this as follows.

\begin{definition}[Simulatable evidence]\label{def:simulatable}
$\evidencerelation$ is \emph{simulatable relative to a trapdoor family $\tdset$ with simulation error $\varepsilon_{\mathsf{nt}}$} if there is a $\ppt$ $\Sim$ such that for every $\evidenceinstance$, every $\td\in\tdset(\evidenceinstance)$, every $\aux_{\mathsf{act}}$ and \emph{every} $\ppt$ distinguisher $D$,
\begin{equation}\label{eq:sim_error}
\bigl|\Pr[D(\Sim(\evidenceinstance,\td,\aux_{\mathsf{act}}))=1]-\Pr[D(\evidencewitness)=1]\bigr|\le\varepsilon_{\mathsf{nt}}(\lambda),
\end{equation}
where $\evidencewitness\gets\protocol.\genwitness(\evidencerelation,\evidenceinstance,\aux_{\mathsf{act}},\aux_{\mathsf{ev}})$, where $\aux_{\mathsf{ev}}$ is the Witness-Provider's input in an honest execution. We require $\varepsilon_{\mathsf{nt}}\in O(\mathsf{negl}(\lambda))$ and call $\evidencerelation$ \emph{perfectly} simulatable if $\varepsilon_{\mathsf{nt}}=0$.
\end{definition}

For \udvs, $\tdset=\{\sk_V\}$ and $\varepsilon_{\mathsf{nt}}$ is the advantage in the \textbf{n}on-\textbf{t}ransferability experiment of Bertram and Lehmann~\cite{bertramdeniability}. Their ECDSA construction achieves non-transferability \emph{unconditionally} ($\varepsilon_{\mathsf{nt}}=0$). Bribability depends on whether the claimant has access to the trapdoor.

We call a $\protocol$ $\genwitness$-\emph{oblivious} if, given $\evidenceinstance$ and $\aux_{\mathsf{act}}$, the run of $\protocol.\genwitness$ is independent of the rest of the execution, except through the claimant's input $\evidencewitness$ to $\protocol.\prove$, i.e., the TTP neither runs, observes, nor records $\protocol.\genwitness$.

\begin{theorem}[Claimant simulatable evidence is not bribable (informal)]\label{thm:vacuity}
Let $\evidencerelation$ be \emph{simulatable} relative to $\tdset$ with simulation error $\varepsilon_{\mathsf{nt}}$ and suppose $\mathsf{view}_C$ contains some $\td\in \mathcal{T}(\evidenceinstance^*)$, where the Witness-Provider never ran $\protocol.\genwitness$ on $\evidenceinstance^*$ and $\Pr[\mathsf{Good}]$ from~\Cref{sec:claim_correctness} is non-negligible for $\evidenceinstance^*$. Then for \emph{every} predicate $\Eval$, every $\briberyrelation=\Augment[\evidencerelation,\Eval]$, every $\genwitness$-\emph{oblivious} $\protocol$, every $\briberyinstance$, and every PPT map $f$ with $\briberywitness = f(\evidencewitness)$
\begin{equation}\label{eq:vacuity}
\bigl|\Pr[\verifyy(\cdot,\pi_{\mathsf{real}})=1]-\Pr[\verifyy(\cdot,\pi_{\mathsf{sim}})=1]\bigr|\le\varepsilon_{\mathsf{nt}}
\end{equation}
where $\pi_{\mathsf{sim}}$ is produced exactly as $\pi_{\mathsf{real}}$ but from $\tilde w_{\mathsf{ev}}\gets\Sim(\evidenceinstance,\td)$. Then the produced evidence is $C$-forgeable. Thus, no claim-correct bribery protocol can ensure that the witness was produced by the \Witprov.
\end{theorem}
Under the hypotheses of \Cref{thm:vacuity}, the incentives collapse, as the claimant can forge the evidence witness.\footnote{
Since~\Cref{thm:vacuity} concerns $\evidencerelation$ rather than who claims, it is independent of which party proves $\briberyrelation$,~\cf~\Cref{desc:three_designs}.
}
The escrow reduces to an unconditional transfer, with the \Ttp serving only as a blind escrow rather than an arbiter. Fair exchange would again require a trusted party~\cite{pagnia1999impossibility}, reinstating the intermediary whose elimination constitutes the digital bribery attack. We sketch a proof in~\Cref{sec:proofs}.

The quantification over every predicate $\Eval$ is achieved by fixing $(\Eval,\briberyinstance,\briberywitness,\timeline)$ (before $\evidencewitness$ is known) and treating the composition $\evidencewitness\mapsto\verifyy(\cdot,\prove(\cdot,\evidencewitness,\cdot))$ as a single $\ppt$ algorithm, so any gap in~\Cref{eq:vacuity} yields a 
simulation distinguisher. With $\varepsilon_{\mathsf{nt}}=0$, the bound is exact, so it is preserved under arbitrary composition and holds even against a computationally unbounded \Ttp.

While~\Cref{thm:vacuity} targets the information needed for successful verification, a second, independent countermeasure route targets \Ttp-decidability. See the proof in~\Cref{sec:proofs}.

\begin{theorem}[Verifier-private evidence is not bribable (informal)]\label{thm:private}
Let $\evidencerelation$ be \emph{verifier-private}, \ie genuine witnesses are indistinguishable from samples of a public distribution $\junk$ to any $\ppt$ algorithm not holding $\sk_V$. Then for every $\Eval$ and every $\protocol$ whose $\verifyy$ runs \emph{without} $\sk_V$, $\Pr[\verifyy=1\mid\text{genuine}]\le\Pr[\verifyy=1\mid\junk]+\mathsf{negl}(\lambda)$. Hence, a correct $\protocol$ must pay out on publicly sampleable random strings, and a sound one must not pay out at all, implying that it is either claim-correct or claim-sound.
\end{theorem}

\Cref{thm:vacuity,thm:private} thus give two independent sufficient conditions for vacuity: \emph{Put the trapdoor in the claimant's hands}, or \emph{deny the \Ttp the verification key}.

\subsubsection{Applying This Countermeasure: A Case Study}\label{sec:two_countermeasures}
We revisit the personal-data bounty of~\Cref{sec:bounty_contract}:
a relying party (RP) is bribed to disclose a wallet holder's identity
attributes to a third-party payer (the \Ttp). Definition~\ref{def:transferable}
identifies two requirements for bribable evidence: \emph{TTP-decidability}
and \emph{claimant-unforgeability}. The following countermeasures target
different requirements, though both depend on how the RP controls its
verifier secret key.

\paragraph{(a) \textbf{Preventing TTP-decidability:} mKVAC and restricted verification}
Suppose identity credentials are not publicly verifiable, \eg they use multi-verifier keyed-verification anonymous
credentials (mKVACs)~\cite{bobolz2025multi} (\cf~\Cref{sec:anonymous_credential_syntax}), so only the designated RP or set of RPs can verify
a presentation with the appropriate verifier secret key $\sk_{\mathsf{RP}}$:
\begin{equation}\label{eq:mkvac_private_verification}
 b=\mathsf{VfPres}(\sk_{\mathsf{RP}},\pk_I,
            \mathsf{pres},\mathsf{ctx},\varphi).
\end{equation}
A public smart contract cannot check a presentation without publicly disclosing this key.
However, \emph{keyed verification alone is insufficient if a bribed RP controls the key}: 
The RP can securely lend the key $\sk_{\mathsf{RP}}$ to a \Ttp running inside a TEE operated and initialized by the briber, by having it decrypted inside that TEE.
The key $\sk_{\mathsf{RP}}$ is thus given only to the \Ttp for verification, rather than publicly disclosed, and the \Ttp's attested code can delete it immediately afterwards.
Similar ideas appear in~\cite{kelkar2024complete,puddu2019teevil}.

A possible defense against such lending is to require the RP to run in a TEE, \ie a \emph{defender-controlled verification TEE}. The RP may host the hardware, but an issuer or trusted certification authority must approve the code and provision it. The RP must not be able to replace it with arbitrary enclave software. The enclave receives a holder's presentation, checks its context and policy using the sealed key, and returns only the minimal authorization result to the local service. It must neither export the key nor produce a signed, logged, or remotely attested \emph{receipt of a particular successful verification}. The output channel must likewise resist being turned into a publicly verifiable verification oracle. An initial attestation of the enclave's code may be necessary for \emph{key provisioning}; the prohibition concerns transferable, \emph{per-presentation} evidence. These are additional deployment and leakage assumptions, not properties provided by mKVAC or TEEs by default.

\ifanonymous
\else
Another solution, which does not rely on a TEE, uses the claimant's ability to forge valid credentials; here, the claimant is the bribed RP.
\fi

\paragraph*{(b) \textbf{Enable claimant-forgeability}}
Suppose the issuer creates \emph{issuer-generated} designated-verifier (DV) signatures for the RP, with no underlying publicly verifiable issuer signature, and the RP can use its secret key to simulate a transcript indistinguishable from genuine issuer evidence (\eg as in mKVACs~\cite{bobolz2025multi}).
\begin{equation}\label{eq:dv_simulated_evidence}
 \begin{aligned}
 \hat\sigma&\gets\mathsf{DSign}_{I\to\mathsf{RP}}
                 (\sk_I,\pk_{\mathsf{RP}},m),\\
 \tilde\sigma&\gets\Sim(\pk_I,\sk_{\mathsf{RP}},m),
          \qquad\hat\sigma\approx_c\tilde\sigma.
 \end{aligned}
\end{equation}
A \Ttp who sees only the submitted DV evidence cannot tell whether the
issuer authenticated the disclosed attributes or the RP fabricated the
transcript. Thus, the claimant-unforgeability required for the digital bribery data bounty contract
fails, since the claimant (here, the RP) can forge any credential verifiable under the verification key $\sk_{\mathsf{RP}}$.
This works \emph{provided the RP can run the simulator}. 
This requirement is crucial, as an RP could \emph{encumber} its key $\sk_{\mathsf{RP}}$ in a TEE that permits verification but refuses simulation, and use an attested verification result to claim that the evidence was genuine. This requires the RP to have been set up in that way from the start of the protocol.
If this is possible, requiring a fresh proof of \emph{complete knowledge} (CK) of the RP's key helps rule out encumbered key access~\cite{kelkar2024complete}.

\paragraph{\textbf{The dual role of trusted hardware}}
At first sight, the two approaches call for \emph{opposite key policies}: 
Preventing TTP-decidability relies on \emph{constraining} the RP's verification capability in approved hardware, whereas preventing claimant-unforgeability relies on the RP retaining \emph{unrestricted} simulation capability (which CK can help establish).
In theory, the TEE setup that prevents TTP-decidability can be extended either to return a verification result $\{0,1\}$ for a presentation or, on request, to provide a simulated presentation that would also verify only within this RP's TEE. While either approach is sufficient to mitigate digital bribery of an RP in this scenario, the two approaches could be combined.

\section{Lessons Learned and Future Work}\label{sec:discussion}
\ifanonymous
\else
We discuss the implications of our attacks, lessons from the digital bribery case studies, and options for countermeasures.
\fi
\paragraph{\textbf{More digital evidence favors the attacker}}
As shown in~\Cref{sec:bribing_austrian_voters}, signed confirmations of support create a bribery risk analogous to the one addressed by receipt-freeness in e-voting~\cite{benaloh1994receipt,delaune2006coercion,lueks2020voteagain}.
This additional digital evidence makes bribed behavior easy to verify, similarly to vote buying~\cite{breckenridge2026bprivacy,fabrega2025vbe}.
From a technical perspective, signing the ballots appears unnecessary.
Authorities should therefore consider whether they need to issue digital or cryptographic artifacts and, if so, how those artifacts could be misused.
\begin{takeaway}
\noindent\textbf{Our takeaway.} Limit and carefully design the issuance of publicly verifiable digital artifacts, \eg credentials, signed receipts, and ballots.
\end{takeaway}


\paragraph{\textbf{Anonymity helps the briber}} 
Unlinkability of digital credential presentations is an explicit design requirement of the EU Digital Identity framework~\cite{EUDI2024}. However, this property also makes it difficult to trace and sanction bribees who offer their credentials for sale: a presentation proving, for instance, $\mathsf{age} \geq 18$ cannot be linked to the holder’s identity, so the misuse cannot be attributed to the original holder.
\begin{takeaway}
 \noindent\textbf{Our takeaway.} 
%
Unlinkability is essential for privacy. To increase resilience against digital bribery, systems must account for this threat, \eg by combining selective disclosure with rate limiting, \ie bounding the number of unlinkable tokens a user can create per time period.
\end{takeaway}

\paragraph{\textbf{Device binding alone does not prevent bribery}}
The EU requires digital credentials to be device bound~\cite{EUDIARF2026}.
However, device binding~\cite{BaldimtsiEtAl2015Recovering,hesse2023bind,durak2024non,celi2026devicebinding,friedrichs2026devicebound,lehmann2026device} alone cannot stop digital bribery.
\emph{Device binding does not imply receipt-freeness}: a willing holder can still operate the bound device to satisfy an external bribery predicate. An analysis must therefore distinguish non-transferability of a device-bound credential or secret key from non-transferability of \emph{evidence of compliance}. This distinction motivates countermeasures beyond device binding,~\cf~\Cref{sec:transferability}.
\begin{takeaway}
\noindent\textbf{Our takeaway.}
    Non-transferable credentials do not imply non-transferable evidence. Device binding may prevent credential copying, but it does not necessarily prevent voluntary, incentivized use.
\end{takeaway}

\paragraph{\textbf{Credentials and signatures must be deniable}} 
As shown in~\Cref{sec:bounty_contract}, publicly verifiable credentials facilitate bribery,~\cf~\Cref{def:transferable}. It seems essential to use cryptographic schemes that allow only a selected set of verifiers to check claims,~\eg multi-verifier keyed-verification anonymous credentials~\cite{bobolz2025multi}. However, limiting the set of verifiers is not enough. An RP must not be able to prove to a third party (\eg a briber) that it was presented with a valid credential, \ie presentations must be deniable,~\eg~\cite{bobolz2025multi}. Time-deniable and short-lived signatures offer an alternative to permanent non-repudiation: they provide authentication during a bounded period, after which signatures become forgeable and hence deniable~\cite{arun2022shortlived,beck2023timedeniable,siniscalchi2024incremental}.
\begin{takeaway}
    \noindent\textbf{Our takeaway.} Publicly verifiable credential presentations and digital signatures should be avoided and replaced with deniable anonymous credential schemes and digital signatures.
\end{takeaway}

\subsection{Implications and future work}\label{sec:future-work}

Our attacks expose an incentive failure that conventional security definitions miss: evidence may be unforgeable and privacy-preserving, yet valuable to an outsider who pays for the action it certifies. Trust-minimized settlement makes this especially troubling in \emph{one-shot} interactions, where strangers can transact without relying on reputation. We identify at least five directions for future research.

\paragraph{\textbf{Deployable and efficient countermeasures}}
The two defenses in \Cref{sec:countermeasures} undermine enforceable payment either by allowing the claimant to simulate evidence that will be accepted or by preventing an outside payer from verifying it. Choosing between them depends on the system. Designated-verifier signatures (DVS) may suit bilateral attestations, whereas multi-verifier keyed-verification anonymous credentials (mKVACs) may suit repeated anonymous eligibility checks~\cite{jakobsson1996designated,bobolz2025multi}. Deniability must survive integration: a verifier that exports signed acceptance logs, API responses, or attestations can recreate a receipt, while hardware-based key restrictions can interfere with simulation~\cite{kelkar2024complete}.

\paragraph{\textbf{Finding a \emph{post-quantum} countermeasure}} Replacing signatures or proofs with post-quantum building blocks does not automatically preserve simulator indistinguishability or verifier privacy. We need constructions with explicit post-quantum security arguments and comparisons of proof size, verification cost, revocation, key management, and interoperability. The goal is a defensible method for selecting a \emph{suitable, deniable, post-quantum} scheme for each evidence channel, rather than a single primitive for every setting.

\paragraph{\textbf{Game theory and mechanism design}}
Cryptographic barriers change incentives but do not by themselves rule out profitable collusion. Future work should model bribers, claimants, verifiers, and auditors as strategic actors, with payoffs determined by evidence reliability, escrow success, detection, and sanctions. Of particular interest are one-shot equilibria in which escrow replaces reputation, and the price of bribery when evidence is imperfect rather than impossible to obtain. Mechanism design offers complementary defenses: randomized audits, reporting rewards, credible penalties, and limits on verifiers' ability to export decisions. The key question is \emph{when and how these interventions can make bribery unprofitable in equilibrium}.

\paragraph{\textbf{AI agents as bribers and bribery targets}}\label{sec:ai_x_crypto}
AI agents should be treated with zero trust. They can automate target discovery, negotiation, and payments~\cite{kobis2025delegation}. \emph{The agents themselves could also be bribed}: an agent granted access to funds, credentials, or institutional decisions might be offered an external reward to violate its principal's policy. This raises a question about delegated authority: what evidence proves an agent's deviation, and can that evidence enforce payment? Research should address delegated keys, tool permissions, and agent-to-agent contracts, while ensuring that accountability logs do not themselves become bribery receipts.

\paragraph{\textbf{Prediction markets and outcome manipulation}}
Prediction markets reward accurate forecasts, but traders with sufficient exposure may also profit by \emph{changing the outcome} being forecast. A position tied to a vote, administrative decision, or oracle report can create incentives to pay an actor who controls that outcome~\cite{chakraborty2016trading,deck2013affecting}. We should quantify when liquidity, settlement rules, and available evidence make intervention profitable, and distinguish information trading from manipulation. An especially concerning combination is an agent that trades, identifies a bribery target, and settles a contingent payment using the market's own infrastructure. We leave the exploration of these possible bribery protocols to future work.

\begin{takeaway}
\noindent\textbf{Our takeaway.} Bribery resistance is a property of \emph{composed systems and incentives}: an individually secure primitive may still enable an enforceable, profitable bargain.
\end{takeaway}
\section{Related Work}\label{sec:related_work}
\label{sec:bribery_blockchain}
Bribes to miners have been studied as consensus attacks~\cite{judmayer2021sok,mccorry2018smart}, while work on DAO governance analyzes vote buying, voting blocs, and the disclosure of voting choices~\cite{fabrega2025vbe,breckenridge2026bprivacy}. In particular, \emph{B-Privacy} quantifies the cost of influencing weighted votes from published tallies~\cite{breckenridge2026bprivacy}. \emph{Liquefaction} and \emph{Complete Knowledge} study, respectively, encumbered control of blockchain keys and its prevention~\cite{liquefaction,kelkar2024complete}; \emph{Breaking Omert\`a} addresses enforceable collusion and whistleblowing~\cite{kelkar2025breaking}. Our adversary instead purchases \emph{off-chain actions} demonstrated by evidence produced for legitimate purposes, rather than acquiring voting power or cryptographic key control.

Our closest predecessor in smart contract research, \emph{The Ring of Gyges}~\cite{gyges16juels}, demonstrates that smart contracts can reward disclosures of secrets and other illicit acts using verifiable evidence. We do not claim novelty for programmable criminal contracts. Rather, we isolate a recurring failure mode: an existing \emph{evidence relation}, often independent of the briber, can be augmented with a briber-selected predicate and linked to conditional payment. We give a general digital-bribery syntax, four concrete case studies involving identity and attestation, and defenses tailored to this composition. \emph{TEEvil}~\cite{puddu2019teevil} instead brokers access to online identities using trusted hardware; our bribee need not surrender the credential, account, or device.

Other work has proposed schemes for attesting to off-chain information:
\emph{Town Crier}~\cite{zhang2016towncrier} and \emph{DECO}~\cite{zhang2020deco} enable authenticated web information to be used in smart contracts or third-party verification. They aim to establish trustworthy provenance, whereas we examine the adverse \emph{incentive effects} of making such evidence verifiable and rewardable. Neither authenticated provenance nor zero knowledge alone establishes receipt-freeness.

In digital identity research, studies of EUDI wallets identify disclosure-related privacy risks~\cite{knabenhans2026privacy,zingg2026credential}; we consider a consenting holder who deliberately uses valid evidence to collect a bribe. Voting systems have long addressed such behavior through receipt-freeness and coercion resistance~\cite{benaloh1994receipt,lueks2020voteagain}. Schemes binding anonymous credentials to people~\cite{hesse2023bind} or devices~\cite{friedrichs2026devicebound,celi2026devicebinding} mitigate impersonation, sharing, or cloning, but do not help against digital bribery, as a bribee could always voluntarily provide a convincing device-binding proof as part of the bribery relation.

\section{Conclusion}\label{sec:conclusion}
Our case studies demonstrate that digital bribery (DB) is a practical and relevant attack vector today. Designers of digital infrastructures should therefore account for it, especially in widely deployed systems that issue cryptographic proofs, such as digital identity systems.
Since digital payment systems enable anonymous rewards and both trusted hardware and cryptography can make a bribee’s compliance verifiable to a briber, generic technical countermeasures appear to be out of reach. Nevertheless, our model shows that in specific attack scenarios, such as bribing relying parties in digital identity systems, cryptographic countermeasures based on designated verifier signatures and deniability can effectively mitigate DB while preserving the privacy guarantees of the underlying system. These approaches could be integrated into existing digital identity infrastructures to increase their resilience against bribery attacks.
Beyond digital identity, our case studies show that DB affects a broad range of applications and that no single solution addresses it. Countering this emerging threat calls for careful engineering and further interdisciplinary research into strategies that make digital infrastructures more robust against the malicious use of cryptographic techniques and secure attestation.

\ifanonymous
\else
\ifCLASSOPTIONcompsoc
  \section*{Acknowledgments}
\else
  \section*{Acknowledgment}
\fi
Ábel Nagy and István András Seres were supported by the Ministry of Culture and
Innovation and the National Research, Development, and Innovation Office within the Quantum Information National
Laboratory of Hungary (Grant No. 2022-2.1.1-NL-2022-00004)
\fi

\bibliography{references}
\bibliographystyle{IEEEtran}

\appendices 

\crefalias{section}{appendix}
\crefalias{subsection}{appendix}
\section{Ethical Considerations}\label{sec:ethical_considerations}
Our work studies how cryptographic evidence generated during legitimate use of digital services can be combined with conditional payments to enable digital bribery.
The formal model identifies a recurring risk across applications while the proof-of-concept case studies establish practical relevance. 
Our proof-of-concept evaluations included legitimate interactions with live services. 
No clinical action was induced and no real monetary rewards were paid during development.
The reviewer case study is a voluntary simulation, with symbolic NFT eligibility independent of the individual recommendation and the paper's final outcome.
Nevertheless, if not mitigated, the concrete constructions can have the potential to be misused in the future. 
We notified the EUDI Wallet security team, the Austrian Federal Computing Centre (BRZ), and NCSC-Hungary and provided the submission version of the paper, and invited their assessment of the findings relevant to their systems.
However, their greater defensive value lies in making this risk and its enabling assumptions explicit and raising awareness, so that researchers can develop defenses and practitioners can account for bribery during protocol design and operation.
The countermeasures we present in \Cref{sec:countermeasures} can prevent particular mechanisms under stated assumptions.
Our findings therefore motivate further research on general prevention of digital bribing attacks and careful protocol engineering for individual applications.
As a generic fix across all application domains seems impossible, making the threat public to raise awareness and facilitate interdisciplinary research is considerably the best method to move forward.

\section{Additional Background}\label{sec:additional_background}

\subsection{Summary of Our Notations}\label{sec:notations}
We summarize the notation used in this paper in~\Cref{tab:notation-summary}.
\begin{table}[t]
  \caption{Summary of our notation used throughout this paper.}
  \label{tab:notation-summary}
  \centering
  \begingroup
  \footnotesize
  \setlength{\tabcolsep}{3pt}
  \renewcommand{\arraystretch}{1.07}
  \begin{tabularx}{\columnwidth}{@{}>{\raggedright\arraybackslash}p{0.39\columnwidth}>{\raggedright\arraybackslash}X@{}}
    \toprule
    \textbf{Notation} & \textbf{Meaning} \\
    \midrule
    \multicolumn{2}{@{}l}{\emph{Basic notation}}\\[-1pt]
    $\mathcal R$ & NP relation \\
    $(x,w)$ & Statement and corresponding witness \\
    $\mathcal L_{\mathcal R}$ & Language induced by $\mathcal R$ \\
    \addlinespace[3pt]
    \multicolumn{2}{@{}l}{\emph{Parties and keys}}\\[-1pt]
    $P,\,(pk_P,sk_P)$ & Party and its public/secret key pair \\
    $\mathcal P$ & Set of settlement-layer payout addresses \\
    $po_{\mathrm{bribee}}$ & Authorized bribee payout address, in $\mathcal P$ \\
    $C$ & Claimant (briber or bribee) submitting a claim \\
    \addlinespace[3pt]
    \multicolumn{2}{@{}l}{\emph{Evidence and bribery relations}}\\[-1pt]
    $\mathcal R_{\mathrm{ev}}$ & Evidence relation \\
    $x_{\mathrm{ev}},\,w_{\mathrm{ev}}$ & Evidence instance and witness \\
    $\mathcal R_{\mathrm{br}}$ & Bribery relation: valid evidence plus briber's conditions \\
    $x_{\mathrm{br}},\,w_{\mathrm{br}}$ & Additional public and private claim data \\
    $\mathsf{Eval}$ & Predicate for additional bribery conditions \\
    $\mathsf{Augment}$ & Operation constructing $\mathcal R_{\mathrm{br}}$ from $\mathcal R_{\mathrm{ev}}$ and $\mathsf{Eval}$ \\
    $X=(x_{\mathrm{ev}},x_{\mathrm{br}})$ & Complete public claim statement \\
    $W=(w_{\mathrm{ev}},w_{\mathrm{br}})$ & Complete claim witness \\
    \bottomrule
  \end{tabularx}
  \endgroup
\end{table}

\subsection{Anonymous Credentials~\mkvred{ and mKVAC}}
\label{sec:anonymous_credential_syntax}
Anonymous credentials, originating in the work of
Chaum~\cite{Chaum1985,Chaum1985Credentials} and
subsequently developed by Brands~\cite{Brands2000}
and Camenisch and
Lysyanskaya~\cite{CamenischLysyanskaya2001,
CamenischLysyanskaya2004}, allow users to
demonstrate possession of certified attributes
without revealing their identities. For our purposes, we only need their high-level syntax.

We use a common high-level syntax for anonymous credentials (AC).
\mkvred{The red additions specialize it to multi-verifier
keyed-verification anonymous credentials (mKVAC)~\cite{bobolz2025multi}.}

\begin{definition}[AC~\mkvred{ and mKVAC} syntax]\label{def:ac_mkvac_syntax}
\normalfont
Let $\mathbf a\in\mathcal A^n$ be a vector of certified attributes,
$\phi:\mathcal A^n\to\{0,1\}$ a predicate,
and $\mathsf{ctx}$ a presentation context.
An $\mathsf{\mkvred{mKV}AC}$ scheme comprises
$\mathsf{Setup}$, $\mathsf{KeyGen}$,
\mkvred{$\mathsf{VKg}$, }$\mathsf{Issue}$, and $\mathsf{Show}$:

\smallskip\noindent\textbf{Setup.}\quad
$\mathsf{\mkvred{mKV}AC.Setup}(1^\lambda\mkvred{,n})\to\mathsf{pp}$
initializes public parameters.

\smallskip\noindent\textbf{Issuer key generation.}\quad
$\mathsf{\mkvred{mKV}AC.KeyGen}(\mathsf{pp})
\to(\mathsf{sk}_I,\mathsf{pk}_I)$
generates the issuer's key pair.

{\color{red}\smallskip\noindent\textbf{Verifier key generation.}\quad
$\mathsf{mKVAC.VKg}(\mathsf{sk}_I)
\to(\mathsf{sk}_V,\mathsf{pk}_V)$
generates a verifier-specific key pair.\par}

\smallskip\noindent\textbf{Issuance.}\quad
The issuer $I$ and holder $U$ execute
\[
\begin{aligned}
\mathsf{\mkvred{mKV}AC.Issue}:\quad
\bigl\langle
&I(\mathsf{sk}_I,\phi),\\[-2pt]
&U(\mathsf{pk}_I,\mkvred{\mathsf{pk}_V,}\mathbf a,\phi)
\bigr\rangle\to(\bot,\mathsf{cred}).
\end{aligned}
\]
The holder obtains a credential on $\mathbf a$\mkvred{, bound to $\mathsf{pk}_V$}.

\smallskip\noindent\textbf{Presentation.}\quad
The holder and verifier $V$ execute
\[
\begin{aligned}
\mathsf{\mkvred{mKV}AC.Show}:\quad
\bigl\langle
&U(\mathsf{pk}_I,\mkvred{\mathsf{pk}_V,}
   \mathsf{cred},\mathsf{ctx},\phi),\\[-2pt]
&V(\mathsf{pk}_I,\mkvred{\mathsf{sk}_V,}
   \mathsf{ctx},\phi)\bigr\rangle\to(\bot,b),
\end{aligned}
\]
where $b\in\{0,1\}$ indicates whether the credential
satisfies $\phi$.
\end{definition}

\mkvred{\noindent\emph{Abstraction.} Note that for mKVAC, the verifier uses secret key $\mathsf{sk}_V$ for acceptance. Thus, credential presentation is not publicly verifiable.}
The scheme satisfies \emph{correctness} if
honestly issued credentials yield accepting
presentations for satisfied predicates;
\emph{unforgeability} if an adversary cannot
produce an accepting presentation without
appropriate issuance; and \emph{unlinkability}
if presentations cannot be linked to one
another or to their issuance transcripts,
beyond information intentionally disclosed
by the presentation policy.

\begin{definition}\label{def:universal_designated_verifier_sigs}
A universal designated-verifier signature (\udvs) scheme has the following
interfaces, for signer $S$, holder $H$, and designated verifier $V$:
\begin{equation*}
\begin{aligned}
(\pk_S,\sk_S)&\gets\skeygen(1^\lambda),
(\pk_V,\sk_V)&\gets\vkeygen(1^\lambda),\\
\sigma&\gets\psignn(\sk_S,m),\\
b&\gets\pverifyy(\pk_S,m,\sigma),\\
\hat\sigma&\gets\dsign(\pk_S,\pk_V,m,\sigma),\\
b'&\gets\dverify(\pk_S,\sk_V,m,\hat\sigma),\\
\widetilde\sigma&\gets\Sim(\pk_S,\sk_V,m).
\end{aligned}
\end{equation*}
The holder computes $\hat\sigma$ from $\sigma$, while $V$ can simulate
an accepting designated-verifier signature using $\sk_V$; $b,b'\in\{0,1\}$.
\end{definition}

\ifanonymous
\else
\subsection{TLSNotary}\label{sec:tls_notary}

We present a $\mathsf{NIZK}$ for proving membership in the $\mathcal{R}_{\mathsf{TLS}}$ relation (\cf~\Cref{fig:algorithms_of_tlsnotary}), under a trusted-notary, inspired by the TLSNotary protocol. The public parameters $\pp = (pk_N, \mathcal{R}_{\mathsf{CA}})$ fix the trusted notary's public key and CA roots. The statement $x = (d,s,R)$ claims that a TLS session at domain $d$, contains bytes $s$ at location $R$. The witness $w=(A,H, st_T, st_H)$, where $A=((c_T,c_{H},t,K), \sigma)$ is the attestation with signature $\sigma$ on $(c_T,c_{H},t,K)$ produced by the notary, $c_T$ a commitment to the TLS transcript $T$, $c_{H}$ a commitment to the server handshake evidence $H =(\mathcal{C}, \sigma_H)$ of the server and $K$ is the ephemeral key. \Cref{fig:algorithms_of_tlsnotary} depicts an NIZK for the $\mathcal{R}_{\mathsf{TLS}}$ relation, for the full protocol specification, we refer the reader to~\cite{tlsnotaryTLSNotaryVerify}. The $\mathsf{NIZK_{TLS}.Prove}(\cdot)$ builds the presentation from a notarized session with witness $w$. Consequently, $\mathsf{NIZK_{TLS}.Verify}(\cdot)$ checks the notary's signature on the attestation $A$ and openings of both commitments, \ie to the transcript and handshake evidence. Then validates the certificate for domain $d$ at time $t$ and verifies the handshake signature binding the identity of the server to the session's ephemeral public key $K$. The protocol presented in~\Cref{fig:algorithms_of_tlsnotary}, is not necessarily zero-knowledge but one can use a ZK proof to demonstrate that the committed values satisfy certain properties.

\begin{figure}[t]
\begin{algobox}

\begin{algoproc}{$\prove(\pp, x,w)$}{}
  \State $(A,H, st_T, st_H))\leftarrow w$
  \State $((c_T,c_H,t,K),\sigma)\leftarrow A$
  \State compute $\pi_T$, the opening of $c_T$ to $s$ at $R$ using $st_T$
  \State compute $\pi_H$, the opening of $c_H$ to $H$ using $st_H$
  \State \Return $(A,H, \pi_T, \pi_H)$
\end{algoproc}
\procsep

\begin{algoproc}{$\mathsf{Verify} (\pp, x,\pi)$}{}
  \State $(A,H,\pi_T,\pi_H)\leftarrow\pi$
  \State $(c_T,c_H,t,K,\sigma)\leftarrow A$
  \State assert $\mathsf{Sig.Verify}(pk_N,(c_T,c_H,t,K), \sigma) = 1$
  \State assert $\mathsf{Com.Open}(c_T,\pi_T,s,R)=1$
  \State assert $\mathsf{Com.Open}(c_H,\pi_H,H)=1$
  \State assert $\mathsf{Cert.Verify}(\mathcal{C}, d, \mathcal{R}_{\mathsf{CA}}, t) = 1$
  \State assert $\mathsf{Sig.Verify}(\mathsf{pk}_{\mathcal{C}}, \mathsf{msg}_K, \sigma_H) = 1$
  \State \Return $1$
\end{algoproc}

\end{algobox}
\caption{Algorithms of an efficient NIZK proving membership in the $\mathcal{R}_{\mathsf{TLS}}$ evidence relation (\cf~\Cref{eq:evidence_tls_relation}).}
\label{fig:algorithms_of_tlsnotary}
\end{figure}

\fi

\ifanonymous
\else
\section{Data Bounty Contract Pseudocode}\label{sec:bribery_protocol_implementations}
This section provides a formal description of the data bounty contract bribery attacks of~\Cref{sec:bounty_contract}. In particular~\Cref{fig:data-bounty-rp} describes the protocol variant in which the relying party is the bribee, while~\Cref{fig:data-bounty-holder} formalizes the protocol where the credential holder discloses voluntarily the requested sensitive data to the bribery smart contract.
\begin{figure}[t]
\begin{algobox}

{\raggedright\spaceskip=0.25em plus 0.1em minus 0.05em
\textbf{Data Bounty Contract (signed data presentation by RP)}}\par\smallskip
\textbf{Public parameters.} Anonymous-credential scheme $\mathsf{AC}$ producing government signed data $d$, with signature $\sigma$, issuer verification key $\mathsf{pk}_I$, target identifier $\mathsf{id}^\star$, requested attribute $\mathsf{attr}^\star$, bounty $\mathsf{amt}_b$, claim deadline $T_c$. The predicate $\mathsf{Eval}(d,\mathsf{id}^\star,\mathsf{attr}^\star)$ tests whether disclosed claims $d$ meets the bounty condition.\par\smallskip
\textbf{Claim relation.} Let $z=(\mathsf{pk}_I,\mathsf{id}^\star,\mathsf{attr}^\star)$ and $w=(d,\sigma)$, where $\sigma$ is a signature over the disclosed data. Define
\[
\begin{aligned}
\mathcal R_{\mathsf{DB}}(z,w)=1\iff {}&
\mathsf{AC.Verify}(\mathsf{pk}_I,d,\sigma)=1\\
&\land\ \mathsf{Eval}(d,\mathsf{id}^\star,\mathsf{attr}^\star)=1.
\end{aligned}
\]

\procsep
\begin{algoproc}{$\mathsf{Setup}(1^\lambda,\mathcal R_{\mathsf{DB}},\mathsf{amt}_b,T_c)$}{}
  \State Deploy contract $C$ funded with $\mathsf{amt}_b$
  \State Store $(z,T_c)$
  \State \Return $C$
\end{algoproc}

\procsep
\begin{algoproc}{$\mathsf{GenWit}(\mathcal R_I,x_I)$}{}
  \State Gov.\ signed credential containing $(d,\sigma)$ is issued (or $\bot$)
  \State \Return $w=(d,\sigma)$
\end{algoproc}

\procsep
\begin{algoproc}{$\mathsf{Prove}(\mathcal R_{\mathsf{DB}},x,w,\mathsf{aux})$}{}
  \State $\pi\leftarrow\mathsf{Commit}(w,\mathsf{po}_{\rm bribee})$
  \State \Return commitment and opening: $(\pi,(w,\mathsf{po}_{\rm bribee}))$
\end{algoproc}

\procsep
\begin{algoproc}{$\mathsf{Act}(\mathcal R_{\mathsf{DB}},x,\mathsf{pk}_{\rm bribee},\mathsf{st})$}{}
  \State Publish the commitment $\pi$ (and potentially auxiliary data)
  \State Wait for commitment to be recorded in contract
  \State Open the commitment and disclose $(w,\mathsf{po}_{\rm bribee})$
  \State \Return updated state $\mathsf{st}'$ and potentially $\mathsf{aux}$
\end{algoproc}

\procsep
\begin{algoproc}{$\mathsf{Verify}(\mathcal R_{\mathsf{DB}},x,\pi,T_c,\mathsf{st}')$}{}
  \State Verify opening of previous commitment: $\pi=\mathsf{Commit}(w,\mathsf{po}_{\rm bribee})$
  \State \textbf{if} $t>T_c$ or $C$ is settled: \Return $(0,\bot)$
  \State Set $z\leftarrow(\mathsf{pk}_I,\mathsf{id}^\star,\mathsf{attr}^\star)$
  \State \textbf{if} $\mathcal R_{\mathsf{DB}}(z,w)\ne1$: \Return $(0,\bot)$
  \State \Return $(1,\mathsf{po}_{\rm bribee})$
\end{algoproc}

\procsep
\begin{algoproc}{$\mathsf{PayOut}(\mathcal R_{\mathsf{DB}},x,\mathsf{po}_{\rm bribee},\mathsf{amt}_b,T_c)$}{}
  \State On accepted claim, transfer $\mathsf{amt}_b$ to $\mathsf{po}_{\rm bribee}$
  \State Mark $C$ settled and \Return $1$; otherwise \Return $0$
\end{algoproc}

\end{algobox}
\caption{Data bounty contract rewarding the submission of a government signed credential disclosing data $d$ of a specific individual (holder). The bribee in this case can be an RP (or any third party collecting the data) issued and signed by the government. Authenticity is verified by the signature checked by $\mathsf{AC.Verify}$.}
\label{fig:data-bounty-rp}
\end{figure}

\begin{figure}[t]
\begin{algobox}
{\textbf{Data Bounty Contract (presentation by holder)}}\par\smallskip
\textbf{Public parameters.} Anonymous-credential scheme $\mathsf{AC}$, issuer verification key $\mathsf{pk}_I$, target identifier $\mathsf{id}^\star$, requested attribute $\mathsf{attr}^\star$, bounty $\mathsf{amt}_b$, claim deadline $T_c$, and NIZK CRS $\mathsf{crs}$. The predicate $\mathsf{Eval}(d,\mathsf{id}^\star,\mathsf{attr}^\star)$ tests whether disclosed claims $d$ meet the bounty condition.\par\smallskip
\textbf{Claim relation.} Let $z=(\mathsf{pk}_I,\mathsf{id}^\star,\mathsf{attr}^\star)$ and $w=(d,\rho)$, where $\rho$ is an anonymous-credential presentation proof. Define
\[
\begin{aligned}
\mathcal R_{\mathsf{DB}}(z,w)=1\iff {}&
\mathsf{AC.Verify}(\mathsf{pk}_I,d,\rho)=1\\
&\land\ \mathsf{Eval}(d,\mathsf{id}^\star,\mathsf{attr}^\star)=1.
\end{aligned}
\]

\procsep
\begin{algoproc}{$\mathsf{Setup}(1^\lambda,\mathcal R_{\mathsf{DB}},\mathsf{amt}_b,T_c)$}{}
  \State Deploy contract $C$ funded with $\mathsf{amt}_b$
  \State Store $(z,T_c,\mathsf{crs})$
  \State \Return $C$
\end{algoproc}

\procsep
\begin{algoproc}{$\mathsf{Act}(\mathcal R_{\mathsf{DB}},x,\mathsf{pk}_{\rm bribee},\mathsf{st})$}{}
  \State Obtain credential $\mathsf{cred}$ and presentation auxiliary data
  \State \Return updated state $\mathsf{st}'$ and $\mathsf{aux}$
\end{algoproc}

\procsep
\begin{algoproc}{$\mathsf{GenWit}(\mathcal R_I,x_I)$}{}
  \State Retrieve a previously issued credential $\mathsf{cred}$ (or \Return $\bot$)
  \State Compute $(d,\rho)\leftarrow\mathsf{AC.Present}(\mathsf{cred},\mathsf{aux})$
  \State \Return $w=(d,\rho)$
\end{algoproc}

\procsep
\begin{algoproc}{$\mathsf{Prove}(\mathcal R_{\mathsf{DB}},x,w,\mathsf{aux})$}{}
  \State Set $z=(\mathsf{pk}_I,\mathsf{id}^\star,\mathsf{attr}^\star)$
  \State $\pi_{\rm ZK}\leftarrow\mathsf{NIZK.Prove}(\mathsf{crs},\mathcal R_{\mathsf{DB}},z,w)$
  \State \Return $\pi=(\pi_{\rm ZK},\mathsf{po}_{\rm bribee})$
\end{algoproc}

\procsep
\begin{algoproc}{$\mathsf{Verify}(\mathcal R_{\mathsf{DB}},x,\pi,T_c,\mathsf{st}')$}{}
  \State Parse $\pi=(\pi_{\rm ZK},\mathsf{po}_{\rm bribee})$
  \State \textbf{if} $t>T_c$ or $C$ is settled: \Return $(0,\bot)$
  \State Set $z=(\mathsf{pk}_I,\mathsf{id}^\star,\mathsf{attr}^\star)$
  \State \textbf{if} $\mathsf{NIZK.Verify}(\mathsf{crs},\mathcal R_{\mathsf{DB}},z,\pi_{\rm ZK})\ne1$: \Return $(0,\bot)$
  \State \Return $(1,\mathsf{po}_{\rm bribee})$
\end{algoproc}

\procsep
\begin{algoproc}{$\mathsf{PayOut}(\mathcal R_{\mathsf{DB}},x,\mathsf{po}_{\rm bribee},\mathsf{amt}_b,T_c)$}{}
  \State On accepted claim, transfer $\mathsf{amt}_b$ to $\mathsf{po}_{\rm bribee}$
  \State Mark $C$ settled and \Return $1$; otherwise \Return $0$
\end{algoproc}

\end{algobox}
\caption{Data bounty contract using an abstract anonymous-credential presentation relation. Issuer authentication is checked within $\mathsf{AC.Verify}$; the outer NIZK hides the presentation witness.}
\label{fig:data-bounty-holder}
\end{figure}

\begin{figure}[t]
\begin{algobox}

\begin{algoproc}{\Setup$(1^\lambda, \relation, d,\amt_{b}, \timeline)$}{}
  \State $(\mathsf{pp},\mathsf{pk}_{\mathsf{TTP}},\pi_{\mathsf{TTP}})\leftarrow \mathsf{TEE}(1^\lambda, \relation, d, \amt_b,\timeline)$
  \State \Return $(\mathsf{pp},\mathsf{pk}_{\mathsf{TTP}},\pi_{\mathsf{TTP}})$
\end{algoproc}

\procsep
\begin{algoproc}{$\act(\relation,x,\pk_{\bribee})$}{}
  \State $\mathsf{DB} \leftarrow \mathsf{DB} \cup \{ (x,w) \}$
  \State $\aux \leftarrow \mathsf{DB}$
  \State \Return $\aux$
\end{algoproc}

\procsep
\begin{algoproc}{$\genwitness (\relation, x,\state,\aux)$}{}
  \State $w\leftarrow \mathsf{Notarize}(\state, x, \aux)$
  \State \Return $w$
\end{algoproc}

\begin{algoproc}{$\prove (\relation, x,\witness)$}{}
  \State $\pi \leftarrow \mathsf{NIZK_{TLS}}.\mathsf{Prove}(\relation_{\mathsf{TLS}},x,w)$
  \State \Return $\pi$
\end{algoproc}

\procsep
\begin{algoproc}{$\verifyy (\relation,x,\pi,\deadline,\aux)$}{}
  \State \textbf{if} $T> T_a$: \Return $\bot$
  \State $b\leftarrow \mathsf{NIZK}.\mathsf{Verify}(\relation_{\mathsf{TLS}},x,\pi, \aux)$
  \State $\textbf{if}$ $b=0$: \Return $\bot$
  \State \Return $(b, \mathsf{po_{\bribee}})$
\end{algoproc}

\procsep
\begin{algoproc}{$\payout (\relation,x,\pk_{\bribee},\amt_b)$}{}
  \State $\mathsf{transfer}(\amt_b, \pk_{\bribee})$
  \State $\mathsf{transfer}(\amt_d, \pk_{\bribee})$
  \State \Return $1$
\end{algoproc}

\end{algobox}
\caption{Algorithms for bribing medical doctors.}
\label{fig:algorithms_for_bribing_doctors}
\end{figure}


\fi

\section{Additional Counter Strategies}
\label{sec:protocol_sim}
In our model the \Ttp takes the role of a verifier \emph{external} to the original protocol interaction. As identified in Section~\ref{sec:countermeasures} bribery resistance at the evidence layer reduces to the requirement that, either 
i) \emph{no object} can be handed to the \Ttp by the claimant that verifies the evidence relation,~\eg  because it rests on a secret not available to the claimant,
or ii) the claimant can \emph{simulate} an execution that produces a verifying witness. 
We now describe a technique that uses this approach on a protocol/API level, mimicking the cryptographic simulation argument.

In cryptography, the canonical solution for simulating an execution is the \emph{OR trick}~\cite{cramer1994proofs,jakobsson1996designated,bertramdeniability} 
which proves (in a witness-indistinguishable way) that ``I know $\evidencewitness$ with $\evidencerelation(\evidenceinstance,\evidencewitness)=1$ \emph{or} I know the secret key of the verifier ($\sk_V$)''.
In our model, this second disjunct uses the trapdoor $\tdset=\{\sk_V\}$ and the simulator $\Sim$ (\ie the claimant) is simply the prover taking that branch. 
It attacks condition~(b) of \Cref{def:transferable} while~(a) remains decidable from public data, so the \Ttp verifies exactly as before, but the proof does not provide information regarding the actual behavior of the claimant holding $\sk_V$ as it could have been simulated.

Relying on this underlying counter strategy, there is also an alternative, yet not recommendable, solution that can achieve the same goal in certain scenarios (such as the EUDIW use case) by different means. Theoretically, it would be possible to provide users with an interface to issue \emph{fake credentials} of arbitrary content, device bound to \emph{non-existent keys}. 
Device binding~\cite{hesse2023bind,durak2024non,lehmann2026device} must be checked in any case by the RP to protect against replay attacks. Thus, a fake credential (that is bound to a public key for which no private key exists) is not usable in the ordinary sense, but would for example mitigate our data bounty contract case study. Here, the fake credential would have the same effect as the simulation of the witness, \ie the information carried by a proof becomes worthless. 

We hereby emphasize that we do not recommend this solution. We merely wish to outline this theoretical possibility and its mapping to our model to illustrate that simulation capabilities can also be used on a protocol/API level to achieve resilience against certain DB attack scenarios. 
 


\section{Additional Security and Privacy Notions}\label{sec:additional_sec_priv_notions}
For the following privacy games, $\mathsf{View}_{\mathcal A}(E)$ is the information available to an indicated PPT observer $\mathcal A$ in execution $E$, including publicly visible action data, contract state, and settlement transactions, as applicable. A leakage function $\mathcal L$ explicitly lists any information that the goal does \emph{not} try to hide; the adversary's auxiliary input and corruption capabilities must also be fixed. Thus, these definitions specify properties relative to an observer class and leakage profile rather than promising unconditional anonymity.

\paragraph{\textbf{Bribee Privacy}}\label{sec:bribee_privacy}
A claimant may need to present sensitive evidence, for example a credential or medical-record attestation, to obtain a reward. Verifying the claim should not force disclosure of the underlying witness or other private bribee data beyond the public statement, the validity of the claim, and any explicitly disclosed settlement information. This is a \emph{witness-confidentiality} notion; it does not automatically conceal whether a claim was made or whether payment occurred.

\begin{definition}[Bribee privacy]\label{def:bribee_privacy}
Let $\pi$ be the claim protocol, $\mathcal C_{\mathsf{be}}$ an observer class (e.g., a curious $\ttp$ operator, the briber, or an outside observer) and $\mathcal L_{\mathsf{be}}$ a leakage function. Let $E_{\mathsf{hon}}(X,W)$ be an honest, successful claim execution with $\briberyrelation(X,W)=1$. The protocol has \emph{bribee privacy} relative to $(\mathcal C_{\mathsf{be}},\mathcal L_{\mathsf{be}})$ if for every $\mathcal A\in\mathcal C_{\mathsf{be}}$ there exists a PPT simulator $\mathcal S_{\mathsf{be}}$ such that, for every valid $(X,W)$,
\[
\bigl(\mathsf{View}_{\mathcal A}(E),\,\mathcal L_{\mathsf{be}}(E)\bigr)
\ \approx_c\ 
\bigl(\mathcal S_{\mathsf{be}}\bigl(1^\lambda,X,\mathcal L_{\mathsf{be}}(E)\bigr),\,\mathcal L_{\mathsf{be}}(E)\bigr),
\]
where $E\leftarrow E_{\mathsf{hon}}(X,W)$. The simulator is not given $W$ or any bribee secret that is absent from $\mathcal L_{\mathsf{be}}$. The leakage profile must specify, in particular, whether the payout address, payment amount, claim timing, and action-related public data are observable.
\end{definition}

\noindent\textbf{Remark.} This captures the intended zero-knowledge use of $\protocol.\prove$ but is stronger than zero knowledge alone if the $\ttp$ sees auxiliary data or the settlement layer leaks the claimant's identity. For the data-bounty and medical-prescription examples (\Cref{sec:case_studies}), the admissible leakage depends on whether the proof and payment run in a public smart contract or inside a confidential TEE.

\paragraph{\textbf{Briber Privacy}}\label{sec:briber_privacy}
Whereas bribee privacy protects a claimant's evidence, briber privacy protects the person or funding source behind an offer. For example, two possible funders might wish to make the same public offer without allowing an outside observer to determine which of them funded it. Such privacy is meaningful only when both choices induce compatible public disclosures; a transparent funding transaction from a known address would immediately defeat it.

\begin{definition}[Briber privacy]\label{def:briber_privacy}
Fix an observer class $\mathcal C_{\mathsf{br}}$ and permitted leakage $\mathcal L_{\mathsf{br}}$. Let $c$ be a \emph{briber configuration} containing the funder's private identity, keys, and funding context, without changing the public $\protocol$ syntax. An adversary $\mathcal A\in\mathcal C_{\mathsf{br}}$ chooses two efficiently samplable, valid configurations $c_0,c_1$ compatible with the \emph{same} public bribery offer $(\briberyrelation,d,\amt_b,\timeline)$ and identical permitted leakage. A challenger samples $b\leftarrow\{0,1\}$, runs an honest protocol execution $E(c_b)$ with the same distribution of prescribed actions and claim outcomes in either branch, and gives $\mathcal A$ its view and the permitted leakage. Let $b'$ be the adversary's guess. The protocol has \emph{briber privacy} if
\[
\left|\Pr[b'=b]-\frac12\right|\leq\mathsf{negl}(\lambda)
\]
for all pairs of $\ppt\adv$\ and admissible configuration.
\end{definition}

\noindent\textbf{Remark.} This is anonymity of the \emph{originator}, not secrecy of the existence or terms of a publicly advertised bribe. If setup or escrow funding directly reveals the briber's identity, the adversary can trivially distinguish different funders; briber privacy then fails. The property therefore depends on the anonymity provided by funding and communication channels, not just on the proof system.

\paragraph{\textbf{Bribe--Action Indistinguishability}}\label{sec:bribe_action_ind}
An institution observing a legitimate action should ideally not be able to determine whether the actor performed it independently or in response to a bribe. We compare executions with the same observable action outcome, separating the action's appearance from the actor's hidden incentive. This is an observer-dependent goal: a publicly recognizable payout or an offer that names the particular action can trivially reveal the difference.

\begin{definition}[Bribe--action indistinguishability]\label{def:indistinguishability}
Fix an observer class $\mathcal C_{\mathsf{act}}$ and leakage $\mathcal L_{\mathsf{act}}$. For each efficiently samplable action scenario $z$, consider two experiments: $E_0(z)$ performs the target action independently of any bribe, while $E_1(z)$ performs the \emph{same type of action} in an honest execution of $\protocol$ associated with a bribe. Only scenarios where both experiments are feasible, have matched distributions of publicly observable action outcomes, and satisfy the same prescribed leakage are admissible. Sample $b\leftarrow\{0,1\}$ and let $\mathcal A\in\mathcal C_{\mathsf{act}}$ see $\mathsf{View}_{\mathcal A}(E_b(z))$ and $\mathcal L_{\mathsf{act}}(E_b(z))$. The protocol has \emph{bribe--action indistinguishability} if, for every PPT $\mathcal A$,
\[
\left|\Pr\!\left[\mathcal A\bigl(\mathsf{View}_{\mathcal A}(E_b(z)),
\mathcal L_{\mathsf{act}}(E_b(z))\bigr)=b\right]-\frac12\right|
\leq\mathsf{negl}(\lambda).
\]
\end{definition}

\noindent\textbf{Remark.} This definition is deliberately stronger than witness secrecy. If the observer can inspect distinct public contract events or learn that an unsuccessful offer was refunded, it may distinguish the two worlds. The prescription and conference-review examples of \Cref{sec:case_studies} illustrate why the identity and capabilities of the observer, especially whether it is the briber, must be stated explicitly.

\ifanonymous
\else
\subsubsection{Action--Payout Unlinkability}\label{sec:action_payout_unlinkability}

Even if observers can see that two actions occurred and that two rewards were paid, they should not necessarily be able to determine which payment corresponds to which action. This protects an \emph{association} rather than hiding the actions, the payments, or the existence of the bribery protocol.

\begin{definition}[Action--payout unlinkability]\label{def:action_payout_unlinkability}
Fix an observer class $\mathcal C_{\mathsf{link}}$ and permitted leakage $\mathcal L_{\mathsf{link}}$. The adversary chooses two admissible action instances $a_0,a_1$ and two authorized payout destinations $p_0,p_1$, together with auxiliary input, such that either matching can be executed successfully and both matchings induce identical permitted leakage. The challenger samples $b\leftarrow\{0,1\}$ and executes two valid claims with matching
\[
 (a_0,p_b)\quad\text{and}\quad(a_1,p_{1-b}).
\]
The adversary observes the two action-side traces and the two settlement-side traces, in the order and with the metadata visible to its observer class, and outputs a bit $b'$. The protocol has \emph{action--payout unlinkability} if, for every PPT adversary in $\mathcal C_{\mathsf{link}}$,
\[
\left|\Pr[b'=b]-\frac12\right|\leq\mathsf{negl}(\lambda).
\]
\end{definition}

\noindent\textbf{Remark.} The game intentionally uses \emph{two} actions and \emph{two} payouts; a single uniquely identifiable bribee can be linked to a payment even when the settlement hides address ownership. Public payout addresses embedded in action evidence, unusual amounts, or exact timestamps may invalidate the required matched-leakage condition. Bribe--action indistinguishability does not, in general, imply this property, nor does unlinkability hide the existence of bribery.

\subsubsection{Whistleblowing Resistance}\label{sec:whistleblowing_resistance}

A participant who later discloses messages or a local protocol transcript should ideally not be able to give a third party \emph{transferable proof} that a particular bribee complied with an offer. In contrast, the mere existence of a public bribery contract cannot generally be denied and does not establish that anyone complied. We therefore formulate a limited notion of \emph{participation-receipt deniability}, not an impossible promise to erase public blockchain history or independently authenticated evidence.

\begin{definition}[Whistleblowing resistance]\label{def:whistleblowing_resistance}
Fix a class $\mathcal C_{\mathsf{wb}}$ of potentially disclosing participants $P$, a class of PPT third-party judges, and permitted leakage $\mathcal L_{\mathsf{wb}}$. Let $T_{\mathsf{pub}}$ be the publicly visible execution record, including any action evidence and settlement facts available independently of $P$. Let $R_P$ be the \emph{participation-related receipt} consisting of protocol messages and local logs that $P$ may disclose, excluding independently verifiable secrets or evidence whose disclosure is explicitly outside the protected leakage profile. A DBP is \emph{whistleblowing-resistant} relative to these choices if, for every $P\in\mathcal C_{\mathsf{wb}}$, there exists a PPT simulator $\mathcal S_P$ such that for every PPT judge $\mathcal J$,
\begin{equation}
 (T_{\mathsf{pub}},R_P)
 \approx_c
 \bigl(T_{\mathsf{pub}},
 \mathcal S_P(1^\lambda,T_{\mathsf{pub}},
 \mathcal L_{\mathsf{wb}})\bigr),
\end{equation}
where the left-hand pair is sampled from an honest execution and the simulator is given the same permitted leakage, but no secret record of whether $P$ personally complied.
\end{definition}

\noindent\textbf{Remark.} This definition protects only the \emph{incremental evidentiary value} of a participant's receipt beyond what the world already reveals. It is unattainable if the disclosed transcript contains a publicly verifiable, identity-bound receipt that the simulator cannot reproduce, or if public settlement directly identifies the recipient. The publicly advertised bribe itself may still be proven to exist. These limitations matter in the medical-prescription and reviewer scenarios of \Cref{sec:case_studies}; they also motivate the countermeasure discussion in \Cref{sec:countermeasures}.
Intuitively, invoking the action through bribery and independently should be indistinguishable to an outsider.

\section{More Bribing Scenarios}\label{sec:more_bribing_scenarios}
\subsection{Identity Lease}\label{sec:identity_lease}
There are numerous (online) services with restrictions, that can only be accessed when some specific condition is met \eg the user is over $18$. Those, who do not meet these conditions, might try to circumvent such safety measures by \eg borrow digital credentials from other users. However, these loopholes require to physically give up the credentials leaving the lender exposed to potential misuse of their identity. With the rise of digital identity systems \eg EUDI wallet, services no longer require physical proof of the credential, but digital \eg the government's signature on a credential attesting that a user is over $18$. One such example is the EU Age Verification protocol where users are required to scan a QR code to present their anonymous credentials and prove that they satisfy certain age limit to access the corresponding services.

\subsection{Secret sharing}\label{sec:secret_sharing}
Suppose a $t$-out-of-$n$ secret sharing scheme is employed to store some secret key on $n$ servers. The secret stays intact if less $t$ of them collude. However, what if there exists some reconstruction box (e.g., TEE) that offers some monetary reward in exchange for shares? A instance, consider an encrypted mempool, where users submit transactions encrypted under a public key whose secret key is $t$-out-of-$n$ shared among $n$ servers The shares are released only after the block's ordering is fixed, so that no one can front-run or censor transactions based on their content. A searcher could deploy a TEE that pays each share some reward $b$. Once it holds $t$ shares, it can decrypt pending transactions early. Since the hardware attestation of the TEE guarantees payment without the servers or briber(s) trusting each other, selling a share can be individually rational. Even though, $t$ or more servers break the scheme's security.

\subsection{Credential issuance}\label{sec:credential_issuance} A briber could potentially influence a credential issuer (\eg member state, federal government) to issue a credential whose attributes do not match the real physical attributes of the briber. 
\fi
\section{Proof Sketches for the Countermeasures}\label{sec:proofs}

\noindent$D_{\mathsf{ctx}}(w)\in\{0,1\}$ denotes the whole digital bribery protocol ($\protocol$) pipeline run on an evidence witness $w = \evidencewitness$ as input. It outputs $1$ iff a claim built from $w$ is accepted by $\protocol.\verifyy$ and paid out.

We sketch the proofs of \Cref{thm:vacuity,thm:private}; full proofs are given in the extended version of the paper. Both follow the same template. Fix $\Eval$, $\protocol$ and the claim context $\mathsf{ctx}=(\pp,\briberyinstance,\actaux,\timeline,\payoutadr)$, \ie everything the claimant feeds into $\protocol.\prove$ and $\protocol.\verifyy$ besides the evidence witness and the data $\briberywitness = f(w)$ computed by a PPT map which may depend on $\mathsf{ctx}$. Then $D_{\mathsf{ctx}}(w)$ runs $\protocol.\prove$ on $(f(w),w)$, then $\protocol.\verifyy$ and $\protocol.\payout$, and outputs $1$ iff $\payoutadr$ is paid. Since all three algorithms and $f$ are $\ppt$ and $\mathsf{ctx}$ is drawn from $\protocol.\genwitness(\mathcal{R}_{ev}, \briberyinstance, \aux)$ once $\mathsf{ctx}$ is fixed, $D_{\mathsf{ctx}}$ is a \emph{single $\ppt$ distinguisher on evidence witnesses}, whatever $\Eval$ is. It uses no secret that neither $\protocol.\verifyy$ nor $\mathsf{ctx}$ contains. Each theorem then follows by feeding this distinguisher into the appropriate indistinguishability game.

Both conclusions violate the \emph{attestation} condition of claim soundness (\Cref{def:soundness}), which requires that the \Witprov produced the witness. If the claimant never queries $\mathcal{O}_{\genwitness}$, then $Q=\emptyset$ and the bad event reduces to $s=1$ whatever the extractor returns. It thus suffices to exhibit a claimant that never queries the oracle and is paid with non-negligible probability in the security parameter.

\paragraph*{\textbf{Proof Sketch of \Cref{thm:vacuity}}}
\emph{(i) Inequality~\eqref{eq:vacuity}.} $D_{\mathsf{ctx}}$ outputs whether $\payoutadr$ is paid for $\pi_{\mathsf{real}}$ on a genuine witness and $\pi_{\mathsf{sim}}$ on $\verifyy(\cdot,\pi_{\mathsf{sim}})$ on $\Sim(\evidenceinstance,\td,\aux_{\mathsf{act}})$. As \Cref{def:simulatable} bounds \emph{every} $\ppt$ distinguisher by $\varepsilon_{\mathsf{nt}}$, \eqref{eq:vacuity} the two payout probabilities differ by at most $\epsilon_{\mathsf{nt}}$. For \udvs, this is a direct reduction to non-transferability~\cite{bertramdeniability}: the adversary announces $m$, receives either $\dsign(\pk_S,\pk_V,m,\sigma)$ or $\Sim(\pk_S,\sk_V,m)$, and outputs $D_{\mathsf{ctx}}$ of it. It needs no $\sigma$. If $\varepsilon_{\mathsf{nt}}=0$, the distributions are identical, so the bound holds against an unbounded \Ttp.
\emph{(ii) $\claimant$-forgeability.} The decider of the NP relation $\evidencerelation$ is itself a $\ppt$ distinguisher, so $\Pr[\evidencerelation(\evidenceinstance,\Sim(\evidenceinstance,\td))=1]\ge 1-\varepsilon_{\mathsf{nt}}$ for attestable $\evidenceinstance$. A claimant holding $\td\in\tdset(\evidenceinstance^*)$ thus outputs valid evidence for an unattested $\evidenceinstance^*$, which violates \Cref{def:transferable}(b).
\emph{(iii) Claim soundness fails.} In the experiment of \Cref{def:soundness}, the adversary with $\view_\claimant\ni\td$ never queries $\mathcal{O}_{\genwitness}$ and submits a proof built from $\widetilde{w}\leftarrow\Sim(\evidenceinstance^*,\td)$ and $f(\widetilde{w})$. By~(i), it is paid with probability at least $p_{\mathsf{hon}}-\varepsilon_{\mathsf{nt}}$ on $\evidenceinstance^*\notin Q$, where $p_{\mathsf{hon}}\ge\Pr[\mathsf{Good}](1-\mathsf{negl}(\lambda))$ which is non-negligible by assumption. So no claim-correct $\protocol$ ensures that the paid evidence was produced by the \Witprov.
Note that the extraction condition alone would \emph{not} be violated: by~(ii), the simulated witness satisfies $\evidencerelation$ and can be extracted. Only the attestation condition captures the forgery. \hfill$\square$

\paragraph*{\textbf{Proof Sketch of \Cref{thm:private}}}
We first need to define \emph{verifier-private evidence}. 

\begin{definition}[Verifier-private evidence]\label{def:verifier_private}
$\evidencerelation$ is \emph{verifier-private} w.r.t.\ $\junk$ if (i)~$\junk(\evidenceinstance)$ is sampleable from public data, (ii)~genuine witnesses and samples of $\junk(\evidenceinstance)$ are indistinguishable to every $\ppt$ algorithm without $\sk_V$, and (iii)~no $\ppt$ algorithm without $\sk_V$ produces valid evidence for an unattested instance (DV-unforgeability).
\end{definition}

\emph{(i) Inequality.} If $\protocol.\verifyy$ runs without $\sk_V$, then $D_{\mathsf{ctx}}$ is a valid distinguisher for the privacy condition, so $|\Pr[\verifyy=1\mid\text{genuine}]-\Pr[\verifyy=1\mid\junk]|\le\mathsf{negl}(\lambda)$.
\emph{(ii) Not both correct and sound.} Consider the claimant that never queries $\mathcal{O}_{\genwitness}$ and submits a proof built from publicly sampled junk. If $\protocol$ is claim-correct, genuine claims are paid with probability $1-\mathsf{negl}(\lambda)$, so by~(i) this claimant is paid on $\evidenceinstance^*\notin Q$ with probability $1-\mathsf{negl}(\lambda)$, and claim soundness fails. If $\protocol$ is claim-sound, junk is paid with negligible probability, so by~(i) genuine claims are too, and claim correctness fails. As junk is public, this holds for every claimant.
Unlike in \Cref{thm:vacuity}, even extraction fails: an extractor returning a valid $W^*$ for the junk claimant would, by \Cref{def:wrapping}, contain valid evidence for an unattested instance, and running $\protocol.\Setup$, the claimant, $\protocol.\verifyy$ and the extractor needs no $\sk_V$. This contradicts~(iii). By the same argument, no \Ttp without $\sk_V$ can decide $\evidencerelation$, \ie \Cref{def:transferable}(a) fails. \hfill$\square$

\Cref{thm:vacuity} holds even if the \Ttp holds $\sk_V$, since non-transferability holds against distinguishers that know $\sk_V$. The \Cref{thm:private} privacy game requires that the \Ttp does not hold $\sk_V$.
Hence the countermeasures of \Cref{sec:two_countermeasures} fail exactly when the claimant cannot run $\Sim$ (\eg its key is encumbered in a TEE not allowing for simulation), or when $\sk_V$ reaches the \Ttp (\eg via TEE key borrowing).
\ifanonymous
\else

\section{Bribery payout mechanisms}\label{sec:bribery_mechanisms}
We detail two natural bribery pay-out mechanisms.
\subsection{Pay-or-Refund}\label{sec:refund_mechanism}
In most bribery use-cases, the briber's locked funds are either paid out to the compliant bribees or the briber can redeem her locked funds after a pre-set time out. The downside of this simple payout mechanism is that it does not provide privacy to the participants, \ie the public knows whether the bribe was taken or not (assuming a transparent blockchain,\eg Ethereum). The next payout mechanism eliminates this unwanted (and unnecessary) leakage.
\subsection{(Private) Pay-or-Burn}
\label{sec:private-pay-or-burn}
How could the briber and bribee keep secret whether the bribe has been taken? As in the preceding design, the bribee is the designated claimant and must submit a witness $\witness$ establishing that the bribed action was carried out. If no valid witness is submitted by $\deadline$, however, the escrowed funds are burned rather than returned to the briber. Although this design may increase the potential cost of the bribe (we defer a game-theoretic and incentive analysis of this mechanism to future work), it may provide greater privacy by eliminating the refund transaction that would otherwise reveal that the bribee failed to claim the payment. This mechanism can be easily implemented using trusted third parties with private state, \eg using a TEE.

Next, we show how pay-or-burn can be implemented (\cf~\Cref{fig:private-pay-or-burn}) even on a transparent
smart-contract platform,~\eg Ethereum\cite{wood2014ethereum}. Let $\mathbb{G}=\langle g\rangle$ be a cyclic group
of prime order $q$, and let
$H_{\mathbb{G}}\colon \mathbb{G}\rightarrow\mathbb{G}$ be modeled as a random
oracle. Let $A=g^a$ and $B=g^b$ be public group elements of the briber and
bribee, respectively, and let $\amt_{b}$ denote the bribe escrowed by the
contract until the claim deadline $T_c$.
\begin{figure}[t]
\centering
\fbox{%
\begin{minipage}{0.94\linewidth}
\textbf{Private Pay-or-Burn}

\medskip
\noindent
\textbf{Bribery-statement.} The prover proves in zero knowledge the following OR relation. 
\[
\begin{aligned}
&\underbrace{
\left(
    \mathcal{R}_{\mathsf{bribe}}(x,w)=1
    \;\land\;
    Y=g^y
\right)
}_{\text{\emph{pay branch}}}
\\[1mm]
{}\lor\;&
\underbrace{
\left(
    t\geq T_c
    \;\land\;
    B=g^b
    \;\land\;
    Y=H_{\mathbb{G}}\!\left(A^b\right)
\right)
}_{\text{\emph{burn branch}}}.
\end{aligned}
\]
\textbf{Public input.}
Public group elements $A=g^a$ and $B=g^b$, bribe instance $x$,
, current blockchain time $t$, and claim
deadline $T_c$.

\textbf{Private input.} Bribee payout $\payoutadr_{\bribee}$ address $Y\in\mathbb{G}$.

\medskip
\noindent
\textbf{Pay branch.}
The bribee samples a fresh $y\sample\mathbb{Z}_q$, so the transferred funds are spendable using $y$. The prover (\ie the bribee) sends a proof-of-knowledge showing that it knows the private $(w,y)$ such that
\[
    \mathcal{R}_{\mathsf{bribe}}(x,w)=1
    \qquad\land\qquad
    Y=g^y .
\]

\medskip
\noindent
\textbf{Burn branch.}
After the claim deadline $T_c$, the prover knows one of the parties' secret keys
and proves, e.g., using $b$,
\[
    t\geq T_c,
    \qquad
    B=g^b,
    \qquad
    Y=H_{\mathbb{G}}\!\left(A^b\right).
\]
Symmetrically, the briber may use $a$ and prove
$A=g^a$ and $Y=H_{\mathbb{G}}(B^a)$.

\medskip
\noindent
If the proof $\pi$ verifies, the contract performs the same public operation
in either branch:
\[
    \mathsf{Transfer}(Y,\amt_{b}) .
\]
\end{minipage}}
\caption{Implementing the private pay-or-burn mechanism on a transparent smart-contract platform, \eg Ethereum~\cite{wood2014ethereum}.
The zero-knowledge OR-proof\cite{cramer1994proofs} hides whether the destination is controlled by
the bribee or is a cryptographic burn address.}
\label{fig:private-pay-or-burn}
\end{figure}
In the burn branch, the burn address equals
\[
    Y_{\mathsf{burn}}
    =
    H_{\mathbb{G}}\!\left(g^{ab}\right).
\]
Even if both $a$ and $b$ later become known, this reveals only the random-oracle input $g^{ab}$, not a scalar $y$ satisfying $g^y=H_{\mathbb{G}}(g^{ab})$. Thus, under discrete-logarithm hardness and modeling $H_{\mathbb{G}}$ as a random oracle, the burn address is unspendable except with negligible probability. In particular, the contract exposes no separate $\mathsf{Pay}$ and $\mathsf{Burn}$ operations.

\paragraph{Settlement indistinguishability}
Let
$\mathsf{View}_{\mathsf{pub}}^{\mathsf{pay}}$ and
$\mathsf{View}_{\mathsf{pub}}^{\mathsf{burn}}$
denote the complete public blockchain views up to and including settlement
in the two executions, respectively. We require
\[
    \mathsf{View}_{\mathsf{pub}}^{\mathsf{pay}}
    \;\approx_c\;
    \mathsf{View}_{\mathsf{pub}}^{\mathsf{burn}} .
\]
Indeed, in the pay branch $Y=g^y$ for
$y\sample\mathbb{Z}_q$, and hence $Y$ is uniform in $\mathbb{G}$.
In the burn branch,
$Y=H_{\mathbb{G}}(g^{ab})$ is likewise a random group element in the
random-oracle model. Zero knowledge hides which branch generated $\pi$, and
the on-chain transfer is identical in both cases. Therefore, assuming a
zero-knowledge proof system, the two public settlement views are
computationally indistinguishable.

This guarantee concerns the public view at settlement time. If the bribee
later spends the funds controlled by $Y$, an observer may retrospectively
infer that the pay branch occurred; hiding such subsequent spending is
orthogonal to the pay-or-burn mechanism.

\fi


\end{document}